\documentclass[journal]{IEEEtran}
\usepackage{cite}
\usepackage{amsmath,amssymb,amsfonts}
\usepackage{algorithm,algcompatible}
\usepackage{graphicx}
\usepackage{textcomp}
\usepackage{xcolor}
\usepackage{cuted}
\usepackage{flushend}
\usepackage{tabularx}
\usepackage{multirow}
\usepackage{algpseudocode}
\usepackage{subcaption}
\usepackage{caption}
\usepackage{float}

\date{July 2026}

\begin{document}

\title{RIS vs. Relay: A DRL-Based Comparison for ISAC Systems}

\author{
\IEEEauthorblockN{Hamidreza Hojjati, S. Mohammad Razavizadeh, and Jiguang He}
\thanks{Hamidreza Hojjati and S. Mohammad Razavizadeha are with the School of Electrical Engineering, Iran University of Science and Technology (IUST), Tehran, Iran (e-mail: h\_hojjati@elec.iust.ac.ir, smrazavi@iust.ac.ir).}
\thanks{Jiguang He is with the School of Computing and Information Technology, Great Bay University, Dongguan 523000, China; the Dongguan Key Laboratory for Intelligence and Information Technology, Dongguan 523000, China; and the Great Bay Institute for Advanced Study (GBIAS), Dongguan 523000, China (e-mail: jiguang.he@gbu.edu.cn).}
}

\maketitle
\begin{abstract}
Integrated sensing and communication (ISAC) in sixth-generation (6G) networks faces significant challenges when direct communication and sensing links are obstructed. This paper presents a unified resource-allocation framework for comparing relay-assisted and reconfigurable intelligent surface (RIS)-assisted ISAC architectures as alternative approaches to overcoming these challenges. Both architectures operate in full-duplex (FD) mode, with the relay employing a bidirectional decode-and-forward (DF) protocol for communication and performing monostatic sensing, whereas the RIS assists communication and sensing through signal reflection. The comparison is conducted under two propagation scenarios: line-of-sight (LoS) sensing with non-line-of-sight (NLoS) communication, and NLoS sensing with NLoS communication. For each architecture, we formulate a nonconvex resource-allocation problem to maximize the aggregate uplink and downlink communication rates, subject to communication QoS, minimum sensing signal-to-interference-plus-noise ratio (SINR) for target detection, and transmit power constraints, while accounting for interference and clutter effects. These problems are modeled as Markov decision processes (MDPs) and solved by twin delayed deep deterministic policy gradient (TD3) and proximal policy optimization (PPO). In single- and two-user settings with one sensing target, increasing the number of RIS elements from 512 to 2048 improves RIS performance, with the 2048-element configuration achieving performance comparable to the relay under the examined conditions. Relays generally achieve higher uplink rates, whereas RISs provide higher downlink rates, while both architectures exhibit comparable sensing SINR, with relay-assisted ISAC performing better under NLoS sensing conditions. Although both algorithms achieve similar final rewards, PPO yields more balanced resource allocation and more consistent QoS satisfaction. 
\end{abstract}
\section{Introduction}
Integrated sensing and communication (ISAC) is a key enabling technology for sixth-generation (6G) wireless networks, allowing communication and sensing to share radio resources within a unified framework. This integration can improve spectral efficiency and reduce hardware complexity, supporting applications such as autonomous driving and smart cities. However, simultaneously achieving reliable communication and accurate sensing remains challenging, particularly in non-line-of-sight (NLoS) environments, where severe propagation loss and signal blockage significantly degrade the performance of both functionalities~\cite{b1,b2}.

Reconfigurable intelligent surfaces (RISs) offer a potential approach to mitigating the effects of NLoS propagation by reconfiguring the wireless propagation environment. A RIS consists of controllable reflecting elements that adjust the phases of incident signals without decoding, regenerating, or amplifying them, thereby offering low-power and low-complexity propagation control~\cite{b8,b9,b10}.
Several studies have explored the potential of RIS-assisted ISAC systems. For example, Liao \emph{et al.} studied the joint optimization of beamforming and RIS phase shifts in a cluttered environment to enhance sensing and communication performance~\cite{b11}. Similarly, Zhu \emph{et al.} investigated a RIS-assisted millimeter-wave ISAC system in which the communication beamforming vector and RIS phase shifts were jointly optimized to improve the communication transmission rate, while the radar waveform was designed to produce a desired beampattern toward specified angles~\cite{b12}. These studies highlight the potential of RIS-based propagation control, although its achievable gains depend on the propagation environment and the number of reflecting elements. In particular, Björnson \emph{et al.} showed that a substantial number of reflecting elements may be required to compensate for severe propagation losses in wireless communication systems~\cite{b13}.

In addition to RIS-assisted architectures, relay-assisted architectures can mitigate propagation loss and signal blockage in NLoS environments by establishing alternative signal paths between the transmitter and receiver. Conventional relay-assisted communications have been extensively studied using different relaying protocols, including amplify-and-forward (AF) and decode-and-forward (DF)~\cite{b3}. In AF relaying, the received signal and noise are amplified and forwarded, whereas DF relaying decodes and regenerates the signal before forwarding, avoiding noise amplification. In addition to these relaying protocols, two-way full-duplex (TW-FD) operation enables simultaneous bidirectional transmission and reception over the same time-frequency resources, potentially improving spectral efficiency and reducing communication latency~\cite{b5,b26}.
In ISAC systems, relays can support communication while enabling sensing operations within the same system architecture. In this context, DF relaying enables separate handling of communication and sensing functions at the relay.
To improve spectral efficiency and support low-latency bidirectional communication alongside real-time sensing, a two-way full-duplex decode-and-forward (TW-FD-DF) relay can serve as a joint sensing and communication (JSC) node. 
Consistent with this approach, Liu \emph{et al.} investigated a cooperative ISAC network in which a micro base station (MiBS) performs monostatic sensing while also acting as a full-duplex decode-and-forward (FD-DF) relay for communication~\cite{b4}. In a related study, Hojjati \emph{et al.} investigated an FD relay-assisted ISAC system in which the base station (BS) and relay cooperatively support bidirectional communication, while the BS also performs monostatic sensing~\cite{b6}. 
However, relay-assisted ISAC faces several interference sources, including residual self-interference (RSI) after self-interference cancellation, uplink-downlink interference, and mutual interference between communication and sensing signals, all of which can degrade system performance.

Although relay-assisted and RIS-assisted architectures have both been investigated for improving ISAC performance, existing studies often adopt different system models, propagation assumptions, optimization objectives, and evaluation metrics. Consequently, their reported results do not provide a consistent basis for comparing the relative performance and trade-offs of these architectures. A systematic comparison under a common evaluation framework, with consistent communication, sensing, deployment, and power-accounting assumptions, is therefore needed to characterize their communication performance and sensing capabilities while accounting for their distinct hardware characteristics.

To address this research gap, we develop a unified resource-allocation framework to compare relay-assisted and RIS-assisted ISAC systems, both operating in FD mode.
The objective in both architectures is to maximize the communication sum rate, defined as the sum of the achievable uplink and downlink user rates. Both formulations consider RSI, communication-sensing interference, and clutter effects, and incorporate minimum uplink and downlink achievable-rate requirements, a minimum sensing signal-to-interference-plus-noise ratio (SINR) constraint, and the corresponding transmit power constraints. The relay-assisted architecture employs TW-FD-DF relay for communication and monostatic sensing, with additional uplink–downlink interference considered in its formulation. The RIS-assisted formulation instead incorporates the unit-modulus constraint on its reflection coefficients. The optimization variables include transmit beamforming and uplink user powers for both architectures, along with RIS phase shifts for the RIS-assisted system.

Given the nonconvex nature of the formulated resource-allocation problems, obtaining solutions using conventional optimization methods can be computationally demanding. Deep reinforcement learning (DRL) offers an alternative for learning resource-allocation policies in complex wireless environments through interaction with the system, without requiring an explicit convex reformulation~\cite{b14,b15,b16}. In our previous work~\cite{b6}, a related relay-assisted ISAC resource-allocation problem was addressed using successive convex approximation (SCA) and deep deterministic policy gradient (DDPG). The results showed comparable performance, with DDPG achieving slightly better results in some cases. Building on this work, the present study investigates DRL-based resource allocation for both relay-assisted and RIS-assisted ISAC architectures using two continuous-control algorithms.
The resource-allocation problems are modeled as Markov decision processes (MDPs).
To evaluate alternative learning mechanisms for continuous resource allocation, we adopt proximal policy optimization (PPO) and twin delayed deep deterministic policy gradient (TD3). PPO is an on-policy algorithm that employs a clipped objective to constrain policy updates and stabilize training~\cite{b17}. In contrast, TD3 is an off-policy actor–critic algorithm that uses experience replay, twin critics, delayed actor updates, and target policy smoothing to mitigate overestimation of action values~\cite{b18}.

The performance of PPO and TD3 is evaluated under two representative propagation scenarios: LoS sensing with NLoS communications and NLoS sensing with NLoS communications. For the RIS-assisted architecture, the number of reflecting elements is varied to identify a configuration with performance comparable to the relay-assisted architecture, which is then used for single-user and two-user evaluations. The algorithms' learning behavior is first examined using the average cumulative reward, followed by a comparative assessment of the downlink rate, uplink rate, and sensing SINR.

The main contributions of this paper are summarized as follows.

\begin{itemize}
\item A unified resource-allocation framework is developed to compare relay-assisted and RIS-assisted FD-ISAC architectures under consistent system assumptions. In the relay-assisted architecture, the relay employs a TW-FD-DF protocol for communication and performs monostatic sensing. The comparison is conducted under two propagation scenarios: LoS sensing with NLoS communication and NLoS sensing with NLoS communication.
\item Architecture-specific optimization problems are formulated to maximize the aggregate uplink and downlink communication rates subject to communication QoS, sensing performance, and transmit power constraints, while accounting for interference and clutter effects. The resulting optimization problems are modeled as MDPs and solved using PPO and TD3 to learn continuous resource-allocation policies for both architectures.
\item The impact of RIS size is investigated to identify a configuration with performance comparable to the relay-assisted architecture under the specified deployment conditions. Using this configuration, both architectures are evaluated in single-user and two-user settings, each with one sensing target, in terms of learning convergence, uplink and downlink rates, and sensing SINR.
\end{itemize}

The remainder of this paper is organized as follows. Section II presents the system models and optimization problems, Section III describes the DRL framework and TD3/PPO implementations, Section IV provides the simulation setup and performance comparison, and Section V concludes the paper.
\begin{figure}[!t]
\centering
\includegraphics[width=\linewidth]{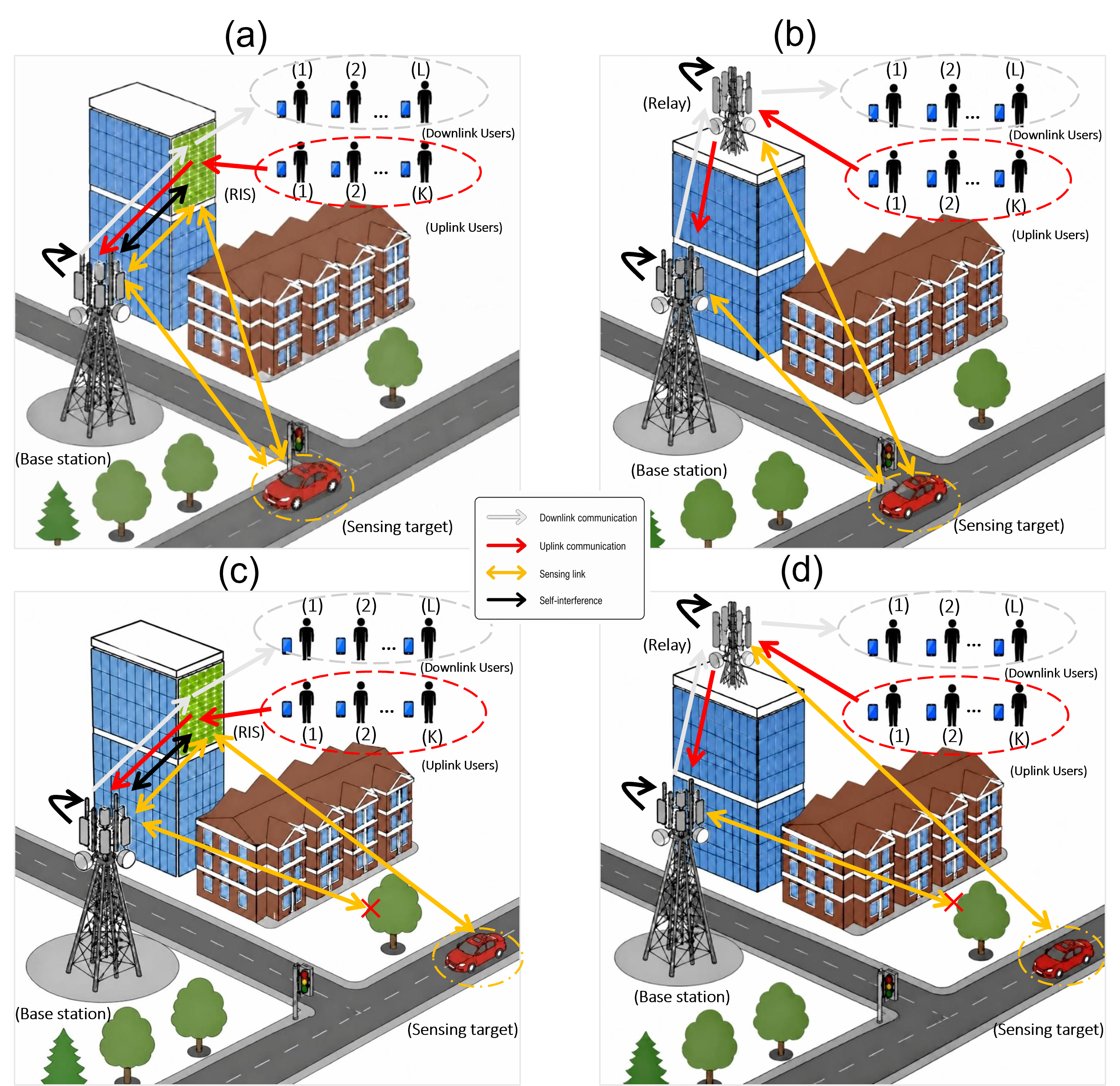}
\caption{Relay- and RIS-assisted ISAC architectures with NLoS communication links and monostatic sensing: (a) RIS-LoS sensing, (b) Relay-LoS sensing, (c) RIS-NLoS sensing, and (d) Relay-NLoS sensing.}
\label{fig:System_Model}
\end{figure}
\section{System Model and Problem Formulation}
\subsection{System model}
Fig.~\ref{fig:System_Model} illustrates the considered relay-assisted and RIS-assisted ISAC architectures. Both architectures operate in FD mode, enabling simultaneous uplink and downlink transmissions over the same time-frequency resources, alongside concurrent sensing operations. Simultaneous transmission and reception introduce self-interference, which is suppressed through practical analog and digital self-interference cancellation techniques, leaving RSI at the FD nodes~\cite{b7}. 
The resulting RSI and mutual interference among communication and sensing signals are incorporated into the corresponding received-signal and SINR models to evaluate the joint communication and sensing performance. The system comprises $K$ uplink users and $L$ downlink users. The BS and relay are equipped with uniform linear arrays (ULAs) comprising $N_t$ transmit antennas and $N_r$ receive antennas, respectively, while each uplink and downlink user is equipped with a single antenna. The RIS consists of $M=M_1M_2$ passive reflecting elements arranged in a uniform planar array (UPA), where $M_1$ and $M_2$ denote the numbers of reflecting elements along the two dimensions of the array, respectively.

To enable a fair comparison, both architectures are evaluated under consistently defined network configurations, propagation conditions, and communication and sensing requirements. All direct communication links between the BS and the users are assumed to be blocked. Hence, communication is established through indirect LoS paths assisted by either the relay or the RIS, while both LoS and NLoS sensing scenarios are investigated.

In the relay-assisted architecture, a TW-FD-DF relay supports bidirectional communication between the BS and communication users by decoding and forwarding their information while independently performing target sensing. Simultaneous bidirectional transmissions introduce uplink–downlink interference, which is incorporated into the corresponding received-signal and SINR models. The relay is assumed to have synchronized transmit and receive chains to support FD operation. Both the BS and the relay perform monostatic sensing, with co-located sensing transmitters and receivers. Accordingly, each node transmits its own sensing signal and receives the corresponding target-reflected echo. For communication, the relay decodes and forwards the received uplink and downlink information to the corresponding destinations, thereby introducing processing delay. Since sensing is performed independently at the BS and relay using their respective transmitted waveforms and received target echoes, this processing delay is not explicitly incorporated into the sensing model. Consequently, the analysis focuses on achievable communication rates and sensing performance, without explicitly evaluating end-to-end latency or delay-constrained throughput.

In the RIS-assisted architecture, a RIS reconfigures the wireless propagation environment to support communication and sensing through controllable phase shifts. For communication, the RIS establishes an indirect propagation path between the BS and communication users. For sensing, the BS performs monostatic sensing, while the RIS facilitates an additional indirect sensing path by reflecting the transmitted signal toward the target and redirecting the target-reflected signal toward the BS.
\subsection{Channel model}
For the relay-assisted and RIS-assisted architectures, the channel models are specified by the following channel vectors and matrices. In the relay-assisted architecture, $\mathbf{h}_{\text{R}\text{U}_k}\in\mathbb{C}^{N_r\times1}$ and
$\mathbf{h}_{\text{D}_l\text{R}}\in\mathbb{C}^{N_t\times1}$ denote the channels from the $k$-th uplink user to the relay and from the relay to the $l$-th downlink user, respectively. The channel vectors $\mathbf{h}_{\text{B}\text{T}},\mathbf{h}_{\text{R}\text{T}}\in\mathbb{C}^{N_r\times1}$ denote the target-to-BS and target-to-relay channels, respectively, whereas $\mathbf{h}_{\text{T}\text{B}},\mathbf{h}_{\text{T}\text{R}}\in\mathbb{C}^{N_t\times1}$ denote the corresponding BS-to-target and relay-to-target channels.
The channels associated with the $N_c$ clutter scattering components are denoted by $\mathbf{h}_{\text{B}\text{C}_i},\mathbf{h}_{\text{R}\text{C}_i}\in\mathbb{C}^{N_r\times1}$ for the channels from the $i$-th clutter scatterer to the BS and relay, respectively, and by
$\mathbf{h}_{\text{C}_i\text{B}},\mathbf{h}_{\text{C}_i\text{R}}\in\mathbb{C}^{N_t\times1}$ for the corresponding channels in the reverse direction.
The channel matrices $\mathbf{H}_{\text{B}\text{R}},\mathbf{H}_{\text{R}\text{B}}\in\mathbb{C}^{N_r\times N_t}$ denote the relay-to-BS and BS-to-relay channels, respectively.
The RSI channel matrices $\mathbf{H}_{\mathrm{SI},\text{B}},\mathbf{H}_{\mathrm{SI},\text{R}}
\in\mathbb{C}^{N_r\times N_t}$ represent the RSI channels at the BS and relay, respectively.

For the RIS-assisted architecture, the channel matrices
$\mathbf{H}_{\text{I}\text{B}}\in\mathbb{C}^{M\times N_t}$ and
$\mathbf{H}_{\text{B}\text{I}}\in\mathbb{C}^{M\times N_r}$
denote the BS-to-RIS and RIS-to-BS channels, respectively.
The channel vectors
$\mathbf{h}_{\text{I}\text{U}_k},\mathbf{h}_{\text{D}_l\text{I}}\in\mathbb{C}^{M\times1}$ represent the uplink-user-to-RIS and RIS-to-downlink-user channels, respectively. Moreover,
$\mathbf{h}_{\text{I}\text{T}},\mathbf{h}_{\text{T}\text{I}}\in\mathbb{C}^{M\times1}$ denote the target-to-RIS and RIS-to-target channels, respectively.
Similarly, $\mathbf{h}_{\text{I}\text{C}_i},\mathbf{h}_{\text{C}_i\text{I}}\in\mathbb{C}^{M\times1}$ represent the $i$-th clutter-scatterer-to-RIS and RIS-to-$i$-th clutter-scatterer channels, respectively.

The propagation channels are modeled based on distance-dependent
large-scale fading and geometric multipath components. The
large-scale fading is characterized by the pathloss
$
\mathrm{PL}(d)
=
C_0
+
10n
\log_{10}
\left(
\frac{d}{d_0}
\right),
$
where the corresponding large-scale channel gain is given by
$
\xi(d)
=
10^{-\frac{\mathrm{PL}(d)}{10}}.
$
Here, $d_0$ denotes the reference distance, $C_0$ represents the
free-space pathloss at the reference distance, and $n$ denotes the
pathloss exponent.
Based on this large-scale channel model, the propagation channels
are represented by deterministic LoS and scattered NLoS
components~\cite{b24}, i.e.,
\begin{equation}
\mathbf{h}
=
\sqrt{\frac{\zeta}{1+\zeta}}
\mathbf{h}^{\mathrm{LoS}}
+
\sqrt{\frac{1}{1+\zeta}}
\mathbf{h}^{\mathrm{NLoS}},
\end{equation}
where $\zeta$ denotes the Rician factor.
The deterministic LoS component is modeled as
$
\mathbf{h}^{\mathrm{LoS}}
=
\sqrt{\xi(d)}
\sqrt{N}
\mathbf{a}(\theta),
$
whereas the scattered NLoS component is expressed as
$
\mathbf{h}^{\mathrm{NLoS}}
=
\sum_{i=1}^{N_c}
\sqrt{\xi_i}
\sqrt{\frac{N}{N_c}}
\kappa_i
\mathbf{a}(\theta_i),
$
where $\xi_i$ denotes the large-scale channel gain associated
with the $i$-th scattering path, and
$\kappa_i\sim\mathcal{CN}(0,1)$ represents its complex
small-scale fading coefficient. The BS and relay are assumed to employ ULAs, and the corresponding array steering vector is given by
$
\mathbf{a}(\theta)
=
\frac{1}{\sqrt{N}}
\left[
1,
e^{j\frac{2\pi d}{\lambda}\sin\theta},
\ldots,
e^{j(N-1)\frac{2\pi d}{\lambda}\sin\theta}
\right]^T,
$
where $d=\lambda/2$ denotes the inter-element spacing, $\lambda$ is the carrier wavelength, and $N$ denotes the number of array elements associated with the corresponding channel. Specifically, $N=N_t$ or $N=N_r$ for the transmit and receive arrays at the BS and relay, respectively. For the matrix-valued propagation channels, a rank-one geometric structure is adopted. Specifically, each matrix-valued channel is constructed from the transmit and receive array steering vectors as
$
\mathbf{H}
=
\sqrt{\xi(d)N_tN_r}\,
\mathbf{a}_{r}(\theta_r)
\mathbf{a}_{t}^{H}(\theta_t),
$
where $\mathbf{a}_{t}(\theta_t)$ and $\mathbf{a}_{r}(\theta_r)$ denote the normalized transmit and receive array steering vectors, respectively. Accordingly, the channel gain includes the array-size-dependent factor $\sqrt{N_tN_r}$, ensuring consistency with the channel-vector model. Since the channel is constructed as the outer product of two steering vectors, it satisfies
$
\operatorname{rank}(\mathbf{H})=1.
$
This rank-one geometric structure is applied consistently to the
matrix-valued propagation channels in both the relay-assisted and
RIS-assisted architectures.

The RSI channels at the BS and the relay are modeled as
\begin{equation}
[\mathbf{H}_{\mathrm{SI}}]_{m,n}
=
\sqrt{\alpha_{\mathrm{SI}}}
e^{-j\frac{2\pi}{\lambda}d_{m,n}},
\end{equation}
where $d_{m,n}$ denotes the distance between the $m$-th receive antenna and the $n$-th transmit antenna, and $\alpha_{\mathrm{SI}}$ represents the residual SI gain.

For the UPA considered for the RIS, following the configuration in~\cite{b21} with an inter-element spacing of $d=\lambda/2$, the corresponding two-dimensional steering vector is defined as
$
\mathbf{a}(u_x,u_y)
=
\frac{1}{\sqrt{M}}\mathbf{a}_2(u_y)\otimes\mathbf{a}_1(u_x),
$
where
$
\mathbf{a}_1(u_x)
=
\left[
1,
e^{j\pi u_x},
\ldots,
e^{j\pi(M_1-1)u_x}
\right]^{T},
$
and
$
\mathbf{a}_2(u_y)
=
\left[
1,
e^{j\pi u_y},
\ldots,
e^{j\pi(M_2-1)u_y}
\right]^{T}.
$
Here, $u_x$ and $u_y$ denote the spatial frequencies along the two dimensions of the UPA. The RIS-related channel vectors and matrices are constructed using the two-dimensional UPA steering vector, following the geometric models described above, respectively, with the UPA steering vector used for the RIS-related array responses. The RIS reflection coefficients are constructed from the phases of the two-dimensional steering vector as
$
\phi_m
=
e^{j\angle[\mathbf{a}(u_x,u_y)]_m}
$
for each $m=1,\ldots,M$, satisfying the unit-modulus constraint $|\phi_m|=1$. Accordingly, the RIS reflection matrix is defined as
$
\mathbf{\Phi}=\operatorname{diag}(\phi_1,\phi_2,\ldots,\phi_M), 
$
where $\operatorname{diag}(\cdot)$ denotes the diagonal matrix whose
diagonal entries are the elements of the argument.
\subsection{Transmitted Signals}
 The transmitted signals of the BS, relay, and uplink users are given by
\begin{align}
\mathbf{x}_{\text{B}}
&=
\sum_{l=1}^{L}
\mathbf{v}_{\text{B}\text{D}_l}s_{\text{D}_l}
+\mathbf{v}_{\text{B}\text{T}}s_{\text{B}\text{T}}, \notag\\
\mathbf{x}_{\text{R}}
&=
\sum_{k=1}^{K}
\mathbf{v}_{\text{R}\text{U}_k}\tilde{s}_{\text{U}_k}
+\sum_{l=1}^{L}
\mathbf{v}_{\text{R}\text{D}_l}\tilde{s}_{\text{D}_l}
+\mathbf{v}_{\text{R}\text{T}}s_{\text{R}\text{T}},
\label{eq:st}\\
x_{\text{U}_k}
&=
\sqrt{p_{\text{U}_k}}\,s_{\text{U}_k}. \notag
\end{align}
Here, $\mathbf{x}_{\text{B}}$, $\mathbf{x}_{\text{R}}$, and $x_{\text{U}_k}$ denote the transmitted signals of the BS, relay, and the $k$-th uplink user, respectively. The BS transmits the downlink information symbol $s_{\text{D}_l}$ using the beamforming vector $\mathbf{v}_{\text{B}\text{D}_l}\in\mathbb{C}^{N_t\times1}$ and the sensing waveform $s_{\text{B}\text{T}}$ using $\mathbf{v}_{\text{B}\text{T}}\in\mathbb{C}^{N_t\times1}$. Likewise, the relay forwards the decoded and re-encoded uplink and downlink information symbols, denoted by $\tilde{s}_{\text{U}_k}$ and $\tilde{s}_{\text{D}_l}$, respectively. Assuming successful decoding and re-encoding, these symbols are considered identical to the original information symbols, i.e., $\tilde{s}_{\text{U}_k}=s_{\text{U}_k}$ and $\tilde{s}_{\text{D}_l}=s_{\text{D}_l}$. The relay transmits them using $\mathbf{v}_{\text{R}\text{U}_k}\in\mathbb{C}^{N_t\times1}$ and $\mathbf{v}_{\text{R}\text{D}_l}\in\mathbb{C}^{N_t\times1}$, respectively. In addition, the relay transmits the sensing waveform $s_{RT}$ using $\mathbf{v}_{\text{R}\text{T}}\in\mathbb{C}^{N_t\times1}$. The $k$-th uplink user transmits the information symbol $s_{\text{U}_k}$ with transmit power $p_{\text{U}_k}$. The original information symbols and sensing waveforms are assumed to have unit average power, i.e.,
$
\mathbb{E}\{|s_{\text{D}_l}|^2\}
=
\mathbb{E}\{|s_{\text{U}_k}|^2\}
=
\mathbb{E}\{|s_{\text{B}\text{T}}|^2\}
=
\mathbb{E}\{|s_{\text{R}\text{T}}|^2\}
=1.
$
The information symbols $\{s_{\text{D}_l}\}_{l=1}^{L}$ and $\{s_{\text{U}_k}\}_{k=1}^{K}$ are mutually independent, and the sensing waveforms are uncorrelated with the communication symbols. The relay symbols $\tilde{s}_{\text{U}_k}$ and $\tilde{s}_{\text{D}_l}$ represent the corresponding decoded and re-encoded information symbols at the relay and hence carry the same information as $s_{\text{U}_k}$ and $s_{\text{D}_l}$, respectively.
\subsection{Received Signals}
The received signals for the relay-assisted architecture are expressed as
\begin{align}
\mathbf{y}_{\text{B}}^{\text{R}}
&=
\mathbf{H}_{\text{B}\text{R}}\mathbf{x}_{\text{R}}
+\alpha_{\text{T}}\mathbf{h}_{\text{B}\text{T}}\mathbf{h}_{\text{T}\text{B}}^{H}\mathbf{x}_{\text{B}}
+\sum_{i=1}^{N_C}
\alpha_{\text{C}_i}\mathbf{h}_{\text{B}\text{C}_i}\mathbf{h}_{\text{C}_i\text{B}}^{H}\mathbf{x}_{\text{B}}
\notag\\
&\quad
+\mathbf{H}_{\mathrm{SI},\text{B}}\mathbf{x}_{\text{B}}
+\mathbf{z}_{\text{B}},
\notag\\
\mathbf{y}_{\text{R}}^{\text{R}}
&=
\sum_{k=1}^{K}\mathbf{h}_{\text{R}\text{U}_k}x_{\text{U}_k}
+\mathbf{H}_{\text{R}\text{B}}\mathbf{x}_{\text{B}}
+\alpha_{\text{T}}\mathbf{h}_{\text{R}\text{T}}\mathbf{h}_{\text{T}\text{R}}^{H}\mathbf{x}_{\text{R}}
\notag\\
&\quad
+\sum_{i=1}^{N_C}
\alpha_{\text{C}_i}\mathbf{h}_{\text{R}\text{C}_i}\mathbf{h}_{\text{C}_i\text{R}}^{H}\mathbf{x}_{\text{R}}
+\mathbf{H}_{\mathrm{SI},\text{R}}\mathbf{x}_{\text{R}}
+\mathbf{z}_{\text{R}},
\notag\\
y_{\text{D}_l}^{\text{R}}
&=
\mathbf{h}_{\text{D}_l\text{R}}^{H}\mathbf{x}_{\text{R}}
+n_{\text{D}_l}.
\label{eq:received_relay}
\end{align}
Here, $\mathbf{y}_{\text{B}}^{\text{R}}$, $\mathbf{y}_{\text{R}}^{\text{R}}$, and $y_{\text{D}_l}^{\text{R}}$ denote the received signals at the BS, relay, and the $l$-th downlink user, respectively.
The scalars $\alpha_\text{T}$ and $\alpha_{\text{C}_i}$ represent the RCS coefficients of the target and the $i$-th clutter scatterer, respectively. 
$\mathbf{z}_{\text{B}}~\text{and}~ \mathbf{z}_{\text{R}}\in\mathbb{C}^{N_r\times1}$ denote the additive white Gaussian noise (AWGN) vectors at the BS and relay, respectively, while $n_{D_l}$ denotes the AWGN at the $l$-th downlink user.

The received signals for the RIS-assisted architecture are expressed as
\begin{align}
\mathbf{y}_{\text{B}}^{\mathrm{I}}
&=
\sum_{k=1}^{K}
\mathbf{H}_{\text{B}\text{I}}^{H}\mathbf{\Phi}\mathbf{h}_{\text{I}\text{U}_k}x_{\text{U}_k}
+
\left(
\mathbf{H}_{\text{B}\text{I}}^{H}\mathbf{\Phi}\mathbf{H}_{\text{I}\text{B}}
+
\mathbf{H}_{\mathrm{SI}, \text{B}}
\right)\mathbf{x}_{\text{B}}
\notag\\
&\quad+
\alpha_{\text{T}}
\left(
\mathbf{h}_{\text{B}\text{T}}
+
\mathbf{H}_{\text{B}\text{I}}^{H}\mathbf{\Phi}\mathbf{h}_{\text{I}\text{T}}
\right)
\left(
\mathbf{h}_{\text{T}\text{B}}^{H}
+
\mathbf{h}_{\text{T}\text{I}}^{H}\mathbf{\Phi}\mathbf{H}_{\text{I}\text{B}}
\right)
\mathbf{x}_{\text{B}}
\notag\\
&\quad+
\sum_{i=1}^{N_C}\alpha_{\text{C}_i}
\left(
\mathbf{h}_{\text{B}\text{C}_i}
+\mathbf{H}_{\text{B}\text{I}}^{H}\mathbf{\Phi}\mathbf{h}_{\text{I}\text{C}_i}
\right)
\notag\\
&\qquad\times
\left(
\mathbf{h}_{\text{C}_i\text{B}}^{H}
+\mathbf{h}_{\text{C}_i\text{I}}^{H}\mathbf{\Phi}\mathbf{H}_{\text{I}\text{B}}
\right)\mathbf{x}_{\text{B}}
\notag\\
&\quad
+\mathbf{z}_{\text{B}},
\notag\\
y_{\text{D}_l}^{\mathrm{I}}
&=
\mathbf{h}_{\text{D}_l\text{I}}^{H}
\mathbf{\Phi}
\mathbf{H}_{\text{I}\text{B}}
\mathbf{x}_{\text{B}}
+n_{\text{D}_l}.
\end{align}
Here, $\mathbf{y}_{\text{B}}^{\mathrm{I}}$ and $y_{\text{D}_l}^{\mathrm{I}}$ denote the received signals at the BS and the $l$-th downlink user, respectively.
The noise terms are defined consistently with the corresponding parameters in the relay-assisted architecture.

Assuming nearly perfect channel state information, zero-mean receiver noise independent of the transmitted symbols, and mutually uncorrelated transmitted streams, the cross-correlation terms vanish, and the average received power reduces to the sum of the individual signal, interference, and noise powers.
\subsection{Sensing SINR}
The sensing SINR at the BS and relay nodes in the relay-assisted architecture is given by 
\begin{equation}
\begin{aligned}
\mathrm{SINR}_{\text{T}}^{\text{B},\text{R}}
=
\frac{
\mathbb{E}\!\left[
\left|
\mathbf{w}_{\text{B}\text{T}}^{H}
\alpha_{\text{T}}
\mathbf{h}_{\text{B}\text{T}}
\mathbf{h}_{\text{T}\text{B}}^{H}
\mathbf{x}_{\text{B}}
\right|^{2}
\right]
}{
\mathbb{E}\!\left[
\left|
\mathbf{w}_{\text{B}\text{T}}^{H}
\left(
\mathcal{I}_{\text{R}}^{\text{B}}
+\mathcal{I}_{\text{C}}^{\text{B}}
+\mathcal{I}_{\text{SI}}^{\text{B}}
+\mathbf{z}_{\text{B}}
\right)
\right|^{2}
\right]
},
\end{aligned}
\label{eq:sa_mod}
\end{equation}
\begin{equation}
\begin{aligned}
\mathrm{SINR}_{\text{T}}^{\text{R}}
=
\frac{
\mathbb{E}\!\left[
\left|
\mathbf{w}_{\text{R}\text{T}}^{H}
\alpha_{\text{T}}
\mathbf{h}_{\text{R}\text{T}}
\mathbf{h}_{\text{T}\text{R}}^{H}
\mathbf{x}_{\text{R}}
\right|^{2}
\right]
}{
\mathbb{E}\!\left[
\left|
\mathbf{w}_{\text{R}\text{T}}^{H}
\left(
\mathcal{I}_{\text{U}}^{\text{R}}
+\mathcal{I}_{\text{B}}^{\text{R}}
+\mathcal{I}_{\text{C}}^{\text{R}}
+\mathcal{I}_{\text{SI}}^{\text{R}}
+\mathbf{z}_{\text{R}}
\right)
\right|^{2}
\right]
}.
\end{aligned}
\label{eq:sa_mm}
\end{equation}
Here, $\mathbf{w}_{\text{B}\text{T}},\mathbf{w}_{\text{R}\text{T}}\in\mathbb{C}^{N_r\times1}$ denote the receive beamforming vectors employed for target sensing at the BS and relay, respectively.
The interference terms in (\ref{eq:sa_mod}) and (\ref{eq:sa_mm}) are defined as follows. $\mathcal{I}_{\text{R}}^{\text{B}}=\mathbf{H}_{\text{B}\text{R}}\mathbf{x}_{\text{R}}$ denotes the interference caused by the relay transmission at the BS, $\mathcal{I}_{\text{U}}^{\text{R}}=\sum_{k=1}^{K}\mathbf{h}_{\text{R}\text{U}_k}x_{\text{U}_k}$ represents the aggregate interference from uplink users at the relay, and $\mathcal{I}_{\text{B}}^{\text{R}}=\mathbf{H}_{\text{R}\text{B}}\mathbf{x}_{\text{B}}$ denotes the interference due to BS transmission at the relay. Moreover, $\mathcal{I}_{\text{C}}^{\text{B}}$ and $\mathcal{I}_{\text{C}}^{\text{R}}$ represent the clutter interference at the BS and relay, respectively, and are given by $\mathcal{I}_{\text{C}}^{\text{B}}=\sum_{i=1}^{N_C}\alpha_{\text{C}_i}\mathbf{h}_{\text{B}\text{C}_i}\mathbf{h}_{\text{C}_i\text{B}}^{H}\mathbf{x}_{\text{B}}$ and $\mathcal{I}_{\text{C}}^{\text{R}}=\sum_{i=1}^{N_C}\alpha_{\text{C}_i}\mathbf{h}_{\text{R}\text{C}_i}\mathbf{h}_{\text{C}_i\text{R}}^{H}\mathbf{x}_{\text{R}}$. The RSI terms at the BS and relay are expressed as $\mathcal{I}_{\mathrm{SI},\text{B}}=\mathbf{H}_{\mathrm{SI},\text{B}}\mathbf{x}_{\text{B}}$ and $\mathcal{I}_{\mathrm{SI},\text{R}}=\mathbf{H}_{\mathrm{SI},\text{R}}\mathbf{x}_{\text{R}}$, respectively.

For the RIS-assisted architecture, the sensing SINR at the BS is given by 
\begin{equation}
\begin{aligned}
\mathrm{SINR}_{\text{T}}^{\text{B},\mathrm{I}}
=
\frac{
\mathbb{E}\!\left[
\left|
\mathbf{w}_{\text{B}\text{T}}^{H}
\mathbf{G}_{\text{T}}
\mathbf{x}_{\text{B}}
\right|^{2}
\right]
}{
\mathbb{E}\!\left[
\left|
\mathbf{w}_{\text{B}\text{T}}^{H}
\left(
\mathcal{I}_{\text{U}}^{\text{B}}
+
\mathcal{I}_{\mathrm{SI}}^{\text{B}}
+
\mathcal{I}_{\text{C}}^{\text{B}}
+
\mathbf{z}_{\text{B}}
\right)
\right|^{2}
\right]
},
\end{aligned}
\label{eq:sa_ss}
\end{equation}
where $\mathbf{w}_{\text{B}\text{T}}\in\mathbb{C}^{N_r\times1}$ denotes the receive beamforming vector for target sensing.

The equivalent target sensing channel in (\ref{eq:sa_ss}), which includes both the direct BS-target-BS link and the RIS-assisted reflected path, is given by $\mathbf{G}_{\text{T}}=\alpha_{\text{T}}\left(\mathbf{h}_{\text{B}\text{T}}+\mathbf{H}_{\text{B}\text{I}}^{H}\mathbf{\Phi}\mathbf{h}_{\text{I}\text{T}}\right)\left(\mathbf{h}_{\text{T}\text{B}}^{H}+\mathbf{h}_{\text{T}\text{I}}^{H}\mathbf{\Phi}\mathbf{H}_{\text{I}\text{B}}\right)$.
The interference terms in the RIS-assisted architecture are defined as $\mathcal{I}_{\text{U}}^{\text{B}}=\sum_{k=1}^{K}\mathbf{H}_{\text{B}\text{I}}^{H}\mathbf{\Phi}\mathbf{h}_{\text{I}\text{U}_k}x_{\text{U}_k}$, which represents the aggregate uplink-user interference received through the RIS, and $\mathcal{I}_{\text{C}}^{\text{B}}=\sum_{i=1}^{N_C}\mathbf{G}_{\text{C}_i}\mathbf{x}_{\text{B}}$, which denotes the clutter interference. The equivalent channel corresponding to the $i$-th clutter scatterer is expressed as $\mathbf{G}_{\text{C}_i}=\alpha_{\text{C}_i}\left(\mathbf{h}_{\text{B}\text{C}_i}+\mathbf{H}_{\text{B}\text{I}}^{H}\mathbf{\Phi}\mathbf{h}_{\text{I}\text{C}_i}\right)\left(\mathbf{h}_{\text{C}_i\text{B}}^{H}+\mathbf{h}_{\text{C}_i\text{I}}^{H}\mathbf{\Phi}\mathbf{H}_{\text{I}\text{B}}\right)$.
Furthermore, the RSI at the BS, including the direct leakage and the RIS-reflected component, is modeled as $\mathcal{I}_{\mathrm{SI}}^{\text{B}}=\left(\mathbf{H}_{\mathrm{SI},\text{I}}+\mathbf{H}_{\text{B}\text{I}}^{H}\mathbf{\Phi}\mathbf{H}_{\text{I}\text{B}}\right)\mathbf{x}_{\text{B}}$.
\subsection{Uplink Data Rate of Communication Users}
The SINRs for decoding the $k$-th uplink user at the relay and the BS in the relay-assisted architecture are given by 

\begin{equation}
\begin{aligned}
\mathrm{SINR}_{k}^{\text{R}\text{U}_k}
=
\frac{
\mathbb{E}\!\left[
\left|
\mathbf{w}_{\text{U}_k}^{H}
\mathbf{h}_{\text{R}\text{U}_k}x_{\text{U}_k}
\right|^{2}
\right]
}{
\mathbb{E}\!\left[
\left|
\mathbf{w}_{\text{U}_k}^{H}
\left(
\mathcal{I}_{\text{MU}}^{\text{R}}
+\mathcal{I}_{\text{B}}^{\text{R}}
+\mathcal{I}_{\text{T}}^{\text{R}}
+\mathcal{I}_{\text{C}}^{\text{R}}
+\mathcal{I}_{\mathrm{SI}}^{\text{R}}
+\mathbf{z}_{\text{R}}
\right)
\right|^{2}
\right]
},
\end{aligned}
\label{eq:UL_relay}
\end{equation}

\begin{equation}
\begin{aligned}
\mathrm{SINR}_{k}^{\text{B}\text{R}}
=
\frac{
\mathbb{E}\!\left[
\left|
\mathbf{w}_{\text{B}\text{R}}^{H}
\mathbf{H}_{\text{B}\text{R}}\mathbf{x}_{\text{R},\text{U}_k}
\right|^{2}
\right]
}{
\mathbb{E}\!\left[
\left|
\mathbf{w}_{\text{B}\text{R}}^{H}
\left(
\mathcal{I}_{\text{R}}^{\text{B}}
+\mathcal{I}_{\text{T}}^{\text{B}}
+\mathcal{I}_{\text{C}}^{\text{B}}
+\mathcal{I}_{\mathrm{SI}}^{\text{B}}
+\mathbf{z}_{\text{B}}
\right)
\right|^{2}
\right]
},
\end{aligned}
\label{eq:UL_BS}
\end{equation}
where $\mathbf{w}_{\text{U}_k}\in\mathbb{C}^{N_r\times1}$ and $\mathbf{w}_{\text{B}\text{R}}\in\mathbb{C}^{N_r\times1}$ denote the receive beamforming vectors employed at the relay and the BS for detecting the signal of the $k$-th uplink user. $\mathbf{x}_{\text{R},\text{U}_k}=\mathbf{v}_{\text{R}\text{U}_k}\tilde{s}_{\text{U}_k}$ denotes the relayed signal corresponding to the $k$-th uplink user.

The interference terms in (\ref{eq:UL_relay}) and (\ref{eq:UL_BS}) are defined as follows. $\mathcal{I}_{\text{MU}}^{\text{R}}=\sum_{k'\neq k}\mathbf{h}_{\text{R}\text{U}_{k'}}x_{\text{U}_{k'}}$ denotes the aggregate multi-user interference at the relay, $\mathcal{I}_{\text{B}}^{\text{R}}=\mathbf{H}_{\text{R}\text{B}}\mathbf{x}_{\text{B}}$ represents the interference caused by the BS transmission at the relay, and $\mathcal{I}_{\text{T}}^{\text{R}}=\alpha_{\text{T}}\mathbf{h}_{\text{R}\text{T}}\mathbf{h}_{\text{T}\text{R}}^{H}\mathbf{x}_{\text{R}}$ denotes the target echo received at the relay. At the BS, $\mathcal{I}_{\text{R}}^{\text{B}}=\mathbf{H}_{\text{B}\text{R}}\mathbf{x}_{\text{R}}$ represents the aggregate relay transmission, while $\mathcal{I}_{\text{T}}^{\text{B}}=\alpha_{\text{T}}\mathbf{h}_{\text{B}\text{T}}\mathbf{h}_{\text{T}\text{B}}^{H}\mathbf{x}_{\text{B}}$ denotes the target echo. The clutter, RSI, and noise terms, namely $\mathcal{I}_{\text{C}}^{\text{R}}$, $\mathcal{I}_{\text{C}}^{\text{B}}$, $\mathcal{I}_{\mathrm{SI}}^{\text{R}}$, and $\mathcal{I}_{\mathrm{SI}}^{\text{B}}$ are defined as in the corresponding received-signal and sensing SINR models.

Since the considered relay employs the DF protocol, successful end-to-end transmission requires successful decoding at both the relay and the BS. Accordingly, under the considered full-duplex DF operation and the assumed negligible processing delay, the achievable uplink rate of the $k$-th user is determined by the weaker hop and is expressed as

\begin{equation}
R_{\text{U}_k}^{\mathrm{R}}
=
\log_2
\left(
1+
\min
\left\{
\mathrm{SINR}_{k}^{\text{R}\text{U}_k},
\mathrm{SINR}_{k}^{\text{B}\text{R}}
\right\}
\right).
\label{eq:Rate_UL_relay}
\end{equation}

For the RIS-assisted architecture, the SINR for decoding the $k$-th uplink user at the BS is given by
\begin{equation}
\begin{aligned}
\mathrm{SINR}_{k}^{\text{B}\text{U}_k}
=
\frac{
\mathbb{E}\!\left[
\left|
\mathbf{w}_{\text{B}\text{I}}^{H}
\mathbf{H}_{\text{B}\text{I}}^{H}
\mathbf{\Phi}
\mathbf{h}_{\text{I}\text{U}_k}
x_{\text{U}_k}
\right|^{2}
\right]
}{
\mathbb{E}\!\left[
\left|
\mathbf{w}_{\text{B}\text{I}}^{H}
\left(
\mathcal{I}_{\text{MU}}^{\text{B}}
+\mathcal{I}_{\mathrm{SI}}^{\text{B}}
+\mathcal{I}_{\text{T}}^{\text{B}}
+\mathcal{I}_{\text{C}}^{\text{B}}
+\mathbf{z}_{\text{B}}
\right)
\right|^{2}
\right]
},
\end{aligned}
\label{eq:UL_RIS}
\end{equation}
where $\mathbf{w}_{\text{B}\text{I}}\in\mathbb{C}^{N_r\times1}$ denotes the receive beamforming vector employed at the BS for detecting the RIS-assisted uplink signal.

The interference terms in (\ref{eq:UL_RIS}) are defined as follows. $\mathcal{I}_{\text{MU}}^{\text{B}}=\mathbf{H}_{\text{B}\text{I}}^{H}\mathbf{\Phi}\sum_{k'\neq k}\mathbf{h}_{\text{I}\text{U}_{k'}}x_{\text{U}_{k'}}$ denotes the aggregate multi-user interference received through the RIS, and $\mathcal{I}_{\text{T}}^{\text{B}}=\mathbf{G}_{\text{T}}\mathbf{x}_{\text{B}}$ represents the target echo observed at the BS through the direct and RIS-assisted propagation paths. The terms $\mathcal{I}_{\mathrm{SI}}^{\text{B}}$ and $\mathcal{I}_{\text{C}}^{\text{B}}$ are defined as in the corresponding RIS-assisted received-signal and sensing SINR models, while $\mathbf{G}_{\text{T}}$ and $\mathbf{G}_{\text{C}_i}$ denote the equivalent target and clutter channels, respectively.

Accordingly, the achievable uplink rate of the $k$-th user in the RIS-assisted architecture is given by
\begin{equation}
R_{\text{U}_k}^{\mathrm{I}}
=
\log_2\!\left(1+\mathrm{SINR}_{k}^{\text{B}\text{U}_k}\right).
\end{equation}
\subsection{Downlink Data Rate of Communication Users}
The SINRs for decoding the information symbol intended for the $l$-th downlink user at the relay and at the destination user in the relay-assisted architecture are given by 

\begin{equation}
\begin{aligned}
\mathrm{SINR}_{\text{D}_l}^{\text{R}\text{B}}
=
\frac{
\mathbb{E}\!\left[
\left|
\mathbf{w}_{\text{R}\text{B}}^{H}
\mathbf{H}_{\text{R}\text{B}}
\mathbf{v}_{\text{B}\text{D}_l}s_{\text{D}_l}
\right|^{2}
\right]
}{
\mathbb{E}\!\left[
\left|
\mathbf{w}_{\text{R}\text{B}}^{H}
\left(
\mathcal{I}_{\text{D},\text{R}}^{\text{R}}
+\mathcal{I}_{\text{U}}^{\text{R}}
+\mathcal{I}_{\text{T}}^{\text{R}}
+\mathcal{I}_{\text{C}}^{\text{R}}
+\mathcal{I}_{\mathrm{SI}}^{\text{R}}
+\mathbf{z}_{\text{R}}
\right)
\right|^{2}
\right]
},
\end{aligned}
\label{eq:sa_mod5}
\end{equation}
\begin{equation}
\begin{aligned}
\mathrm{SINR}_{\text{D}_l}^{\text{D}_l\text{R}}
=
\frac{
\mathbb{E}\!\left[
\left|
\mathbf{h}_{\text{D}_l\text{R}}^{H}
\mathbf{v}_{\text{R}\text{D}_l}\tilde{s}_{\text{D}_l}
\right|^{2}
\right]
}{
\mathbb{E}\!\left[
\left|
\mathcal{I}_{\text{D},\text{R}}^{\text{D}_l}
+\mathcal{I}_{\text{U}}^{\text{D}_l}
+\mathcal{I}_{\text{T}}^{\text{D}_l}
+{n}_{\text{D}_l}
\right|^{2}
\right]
}.
\end{aligned}
\label{eq:sa_mod6}
\end{equation}
Here, $\mathbf{w}_{\text{R}\text{B}}\in\mathbb{C}^{N_r\times1}$ denotes the receive beamforming vector employed at the relay for decoding the BS-to-relay transmission.

The interference terms in (\ref{eq:sa_mod5}) and (\ref{eq:sa_mod6}) are defined as follows.
$\mathcal{I}_{\text{D},\text{R}}^{\text{R}}
=
\mathbf{H}_{\text{R}\text{B}}
\sum_{i\in\mathcal{D}\backslash l}
\mathbf{v}_{\text{B}\text{D}_i}s_{\text{D}_i}$
denotes the interference from the other downlink data streams transmitted by the BS, and
$\mathcal{I}_{\text{U}}^{\text{R}}
=
\sum_{k=1}^{K}
\mathbf{h}_{\text{R}\text{U}_k}x_{\text{U}_k}$
represents the aggregate uplink-user interference at the relay. The target echo and clutter interference at the relay are respectively given by
$\mathcal{I}_{\text{T}}^{\text{R}}
=
\alpha_{\text{T}}
\mathbf{h}_{\text{R}\text{T}}
\mathbf{h}_{\text{T}\text{R}}^{H}
\mathbf{x}_{\text{R}}$
and
$\mathcal{I}_{\text{C}}^{\text{R}}
=
\sum_{i=1}^{N_C}
\alpha_{\text{C}_i}
\mathbf{h}_{\text{R}\text{C}_i}
\mathbf{h}_{\text{C}_i\text{R}}^{H}
\mathbf{x}_{\text{R}}$.
The RSI is given by
$\mathcal{I}_{\mathrm{SI}}^{\text{R}}
=
\mathbf{H}_{\mathrm{SI},\text{R}}\mathbf{x}_{\text{R}}.$

At the downlink destination, the interference from the other downlink streams transmitted by the relay is given by
$\mathcal{I}_{\text{D},\text{R}}^{\text{D}_l}
=
\mathbf{h}_{\text{D}_l\text{R}}^{H}
\sum_{i\in\mathcal{D}\backslash l}
\mathbf{v}_{\text{R}\text{D}_i}\tilde{s}_{\text{D}_i}$.
The forwarded uplink signals cause the interference
$\mathcal{I}_{\text{U}}^{\text{D}_l}
=
\mathbf{h}_{\text{D}_l\text{R}}^{H}
\sum_{k=1}^{K}
\mathbf{v}_{\text{R}\text{U}_k}\tilde{s}_{\text{U}_k}$,
while the sensing signal transmitted by the relay contributes
$\mathcal{I}_{\text{T}}^{\text{D}_l}
=
\mathbf{h}_{\text{D}_l\text{R}}^{H}
\mathbf{v}_{\text{R}\text{T}}s_{\text{R}\text{T}}$.

Since the considered relay employs the DF protocol, successful end-to-end transmission requires successful decoding over both hops. Therefore, the achievable downlink rate of the $l$-th user in the relay-assisted architecture is determined by the bottleneck hop and is given by
\begin{equation}
R_{\text{D}_l}^{\mathrm{R}}
=
\log_2
\left(
1+
\min
\left\{
\mathrm{SINR}_{\text{D}_l}^{\text{R}\text{B}},
\mathrm{SINR}_{\text{D}_l}^{\text{D}_l\text{R}}
\right\}
\right).
\label{eq:Rate_DL_relay}
\end{equation}

For the RIS-assisted architecture, the SINR for decoding the information symbol intended for the $l$-th downlink user is given by 

\begin{equation}
\begin{aligned}
\mathrm{SINR}_{\text{D}_l}^{\text{D}_l\text{B}}
=
\frac{
\mathbb{E}\!\left[
\left|
\mathbf{h}_{\text{D}_l\text{I}}^{H}
\mathbf{\Phi}
\mathbf{H}_{\text{I}\text{B}}
\mathbf{v}_{\text{B}\text{D}_l}s_{\text{D}_l}
\right|^{2}
\right]
}{
\mathbb{E}\!\left[
\left|
\mathcal{I}_{\text{D},\text{B}}^{\text{D}_l}
+
\mathcal{I}_{\text{T},\text{B}}^{\text{D}_l}
+
{n}_{\text{D}_l}
\right|^{2}
\right]
},
\end{aligned}
\label{eq:sa_mod1}
\end{equation}
where
$\mathcal{I}_{\text{D},\text{B}}^{\text{D}_l}
=
\mathbf{h}_{\text{D}_l\text{I}}^{H}
\mathbf{\Phi}
\mathbf{H}_{\text{I}\text{B}}
\sum_{i\in\mathcal{D}\backslash l}
\mathbf{v}_{\text{B}\text{D}_i}s_{\text{D}_i}$
denotes the interference from the other downlink data streams transmitted by the BS. The BS sensing signal contributes the interference
$\mathcal{I}_{\text{T},\text{B}}^{\text{D}_l}
=
\mathbf{h}_{\text{D}_l\text{I}}^{H}
\mathbf{\Phi}
\mathbf{H}_{\text{I}\text{B}}
\mathbf{v}_{\text{B}\text{T}}s_{\text{B}\text{T}}$.

Accordingly, the achievable downlink rate of the $l$-th user in the RIS-assisted architecture is given by
\begin{equation}
R_{\text{D}_l}^{\mathrm{I}}
=
\log_2
\left(
1+
\mathrm{SINR}_{\text{D}_l}^{\text{D}_l\text{B}}
\right).
\end{equation}
\subsection{Optimization Formulation}
The optimization variable set for the relay-assisted architecture is defined as 
$
\mathcal{X}
=
\left\{
\{\mathbf{v}_{\text{B}\text{D}_l}\}_{l=1}^{L},
\mathbf{v}_{\text{B}\text{T}},
\{\mathbf{v}_{\text{R}\text{U}_k}\}_{k=1}^{K},
\{\mathbf{v}_{\text{R}\text{D}_l}\}_{l=1}^{L},
\mathbf{v}_{\text{R}\text{T}},
\{p_{\text{U}_k}\}_{k=1}^{K}
\right\}.
$
The optimization problem for the relay-assisted architecture is formulated as
\begin{equation}
\begin{aligned}
\max_{\mathcal{X}} \quad
& \sum_{k=1}^{K} R_{\text{U}_k}^{\text{R}}
+\sum_{l=1}^{L} R_{\text{D}_l}^{\text{R}} \\[1mm]
\text{s.t.}\quad
& R_{\text{U}_k}^{\text{R}}\ge \tau^{\text{UL}}, \quad \forall k,\\
& R_{\text{D}_l}^{\text{R}}\ge \tau^{\text{DL}}, \quad \forall l,\\
& \mathrm{SINR}_{\text{T}}
=
\mathrm{SINR}_{\text{T}}^{\text{B},\text{R}}
\ge \gamma^{\text{T}},\\
& P_{\text{B}} =
\sum_{l=1}^{L}\|\mathbf{v}_{\text{B}\text{D}_l}\|^{2}
+\|\mathbf{v}_{\text{B}\text{T}}\|^{2}
\le P_{\text{B}}^{\max},\\
& 0\le p_{\text{U}_k}\le P_{\text{UL}}, \quad \forall k,\\
& P_{\text{R}} =
\sum_{k=1}^{K}\|\mathbf{v}_{\text{R}\text{U}_k}\|^{2}
+\sum_{l=1}^{L}\|\mathbf{v}_{\text{R}\text{D}_l}\|^{2}
+\|\mathbf{v}_{\text{R}\text{T}}\|^{2}
\le P_{\text{R}}^{\max}.
\end{aligned}
\label{eq:opp1}
\end{equation}
The optimization problem for the relay-assisted architecture is formulated in (\ref{eq:opp1}) to maximize the system sum rate subject to the communication QoS, sensing, and transmit-power constraints. Specifically, the objective maximizes the aggregate achievable rates of all uplink and downlink users. The first and second constraints impose the minimum required rates for the uplink and downlink users, respectively, where $\tau^{\text{UL}}$ and $\tau^{\text{DL}}$ denote the corresponding QoS thresholds. The third constraint imposes the sensing QoS requirement. Since the BS and relay perform monostatic sensing independently, $\mathrm{SINR}_{\text{T}}^{\text{B},\text{R}}$ is considered under LoS sensing conditions, as it typically achieves the highest value. Under NLoS sensing conditions, $\mathrm{SINR}_{\text{T}}^{\text{R}}$ is considered because only the relay performs sensing. Accordingly, $\gamma^{\text{T}}$ denotes the minimum required sensing SINR. The transmit-power constraints limit the powers of the BS, each uplink user, and the relay to their respective maximum allowable values. 

The optimization variable set for the RIS-assisted architecture is given by
$
\mathcal{Y}
=
\left\{
\{\mathbf{v}_{\text{B}\text{D}_l}\}_{l=1}^{L},
\mathbf{v}_{\text{B}\text{T}},
\{p_{\text{U}_k}\}_{k=1}^{K},
\mathbf{\Phi}
\right\}.
$
For the RIS-assisted architecture, the optimization problem is formulated as
\begin{equation}
\begin{aligned}
\max_{\mathcal{Y}} \quad
& \sum_{k=1}^{K} R_{\text{U}_k}^{\text{I}}
+\sum_{l=1}^{L} R_{\text{D}_l}^{\text{I}} \\[1mm]
\text{s.t.}\quad
& R_{\text{U}_k}^{\text{I}}\ge \tau^{\text{UL}}, \quad \forall k,\\
& R_{\text{D}_l}^{\text{I}}\ge \tau^{\text{DL}}, \quad \forall l,\\
& \mathrm{SINR}_{\text{T}}=\mathrm{SINR}_{\text{T}}^{\text{B},\text{I}}\ge \gamma^{\text{T}},\\
& P_{\text{B}} =\sum_{l=1}^{L}\|\mathbf{v}_{\text{B}\text{D}_l}\|^{2}
+\|\mathbf{v}_{\text{B}\text{T}}\|^{2}
\le P_{\text{B}}^{\max},\\
& 0\le p_{\text{U}_k}\le P_{\text{UL}}, \quad \forall k,\\
& |\phi_m|=1, \quad m=1,\ldots,M.
\end{aligned}
\label{eq:opp2}
\end{equation}
For the RIS-assisted architecture, the optimization problem is formulated in (\ref{eq:opp2}) using the same sum-rate objective and communication QoS constraints. In this architecture, the third constraint imposes the minimum required sensing SINR at the BS. The transmit-power constraints limit the BS and uplink-user transmit powers to their respective maximum values, while the last constraint enforces the unit-modulus property of the RIS reflection coefficients. 

It is worth noting that the receive beamforming vectors are not included in $\mathcal{X}$ and $\mathcal{Y}$ as independent optimization variables. For given transmit beamforming vectors, uplink transmit powers, and RIS reflection coefficients, each receive beamforming vector is obtained in closed form by maximizing the corresponding SINR through a generalized Rayleigh quotient. Accordingly, the receive beamforming vectors are determined according to the generalized Rayleigh quotient solution in \cite{b6,b22}, while the optimization focuses on the transmit beamforming vectors and uplink transmit powers, along with the RIS reflection matrix in the RIS-assisted architecture.
\section{DRL-based Method}
Both optimization problems in (\ref{eq:opp1}) and (\ref{eq:opp2}) are highly non-convex due to the coupling among the optimization variables and the non-convex communication and sensing constraints. Consequently, obtaining their globally optimal solutions using conventional optimization methods is generally computationally challenging. To address this challenge, a DRL-based framework is adopted to learn resource allocation policies for both relay-assisted and RIS-assisted ISAC architectures.
\subsection{MDP Model}
The formulated optimization problems are modeled as MDPs, where the DRL agent interacts with the wireless environment through sequential observations, resource allocation actions, and performance feedback. The MDP is characterized by the state space, action space, reward function, and state transition model. These components are defined according to the structure of each of the relay-assisted and RIS-assisted architectures.
\subsubsection{State Space}
The state of the DRL agent is defined as
\begin{equation}
\begin{aligned}
\mathcal{S}=
\Big\{
&\{\mathbf{h}_{\text{R}\text{U}_k}\}_{k=1}^{K},
\{\mathbf{h}_{\text{D}_l\text{R}}\}_{l=1}^{L},
\mathbf{H}_{\text{R}\text{B}},
\mathbf{H}_{\text{B}\text{R}},\\
&
\mathbf{h}_{\text{B}\text{T}},
\mathbf{h}_{\text{T}\text{B}},
\mathbf{h}_{\text{R}\text{T}},
\mathbf{h}_{\text{T}\text{R}}
\Big\},
\end{aligned}
\end{equation}
where the state consists of the instantaneous CSI of the communication and sensing links required for resource allocation. The channel realizations are generated according to the corresponding geometric configurations, taking into account the propagation distances and geometric angles of the involved links.

For the RIS-assisted architecture, the relay-related communication and sensing channels
$\{\mathbf{h}_{\text{R}\text{U}_k}\}_{k=1}^{K}$,
$\{\mathbf{h}_{\text{D}_l\text{R}}\}_{l=1}^{L}$,
$\mathbf{H}_{\text{R}\text{B}}$,
$\mathbf{H}_{\text{B}\text{R}}$,
$\mathbf{h}_{\text{R}\text{T}}$,
and
$\mathbf{h}_{\text{T}\text{R}}$
are replaced by their corresponding RIS-assisted channels
$\{\mathbf{h}_{\text{I}\text{U}_k}\}_{k=1}^{K}$,
$\{\mathbf{h}_{\text{D}_l\text{I}}\}_{l=1}^{L}$,
$\mathbf{H}_{\text{I}\text{B}}$,
$\mathbf{H}_{\text{B}\text{I}}$,
$\mathbf{h}_{\text{I}\text{T}}$,
and
$\mathbf{h}_{\text{T}\text{I}}$,
respectively, whereas the direct BS-target channels
$\mathbf{h}_{\text{B}\text{T}}$ and $\mathbf{h}_{\text{T}\text{B}}$
remain unchanged.
The clutter and RSI channels are not included in the state representation, as they are assumed to be independent of the resource allocation decisions considered in this study. Nevertheless, their effects are explicitly incorporated into the received signal models, the corresponding SINR expressions, and the reward evaluation.
\subsubsection{Action Space}
For the relay-assisted architecture, the action selected by the DRL agent is defined as
\begin{equation}
\begin{aligned}
\mathcal{A}=
\Big\{
&
\{\mathbf{v}_{\text{B}\text{D}_l}\}_{l=1}^{L},
\mathbf{v}_{\text{B}\text{T}},
\{\mathbf{v}_{\text{R}\text{U}_k}\}_{k=1}^{K},
\\
&
\{\mathbf{v}_{\text{R}\text{D}_l}\}_{l=1}^{L},
\mathbf{v}_{\text{R}\text{T}},
\{p_{\text{U}_k}\}_{k=1}^{K}
\Big\}.
\end{aligned}
\end{equation}
The action comprises the transmit beamforming vectors at the BS and relay, together with the transmit powers of the uplink users.

For the RIS-assisted architecture, the relay-related transmit beamforming vectors
$\{\mathbf{v}_{\text{R}\text{U}_k}\}_{k=1}^{K}$,
$\{\mathbf{v}_{\text{R}\text{D}_l}\}_{l=1}^{L}$,
and $\mathbf{v}_{\text{R}\text{T}}$
are replaced by a low-dimensional representation of the RIS phase configuration. Specifically, the DRL agent selects $L$ angular parameters
$\{\theta_{\text{D}\text{L}_l}\}_{l=1}^{L}$,
$K$ angular parameters
$\{\theta_{\text{U}\text{L}_k}\}_{k=1}^{K}$,
and one angular parameter $\theta_{\text{S}}$, corresponding to the downlink users, uplink users, and monostatic sensing direction, respectively. The associated spatial frequencies are obtained as
\begin{equation}
u_{\text{D}\text{L}_l}=\sin(\theta_{\text{D}\text{L}_l}),\quad
l=1,\ldots,L,
\end{equation}
\begin{equation}
u_{\text{U}\text{L}_k}=\sin(\theta_{\text{U}\text{L}_k}),\quad
k=1,\ldots,K,
\end{equation}
and
\begin{equation}
u_{\text{S}}=\sin(\theta_{\text{S}}).
\end{equation}
The DRL agent additionally selects $K+L+1$ combination weights, denoted by
$\{\psi_{\text{D}\text{L}_l}\}_{l=1}^{L}$,
$\{\psi_{\text{U}\text{L}_k}\}_{k=1}^{K}$,
and $\psi_{\text{S}}$. These weights are normalized before combining the steering vectors, following the general concept of weighted codebook design for RIS-assisted communications~\cite{b25}. The resulting complex RIS response is then obtained as
\begin{equation}
\begin{aligned}
\tilde{\boldsymbol{\phi}}
&=
\sum_{l=1}^{L}
\bar{\psi}_{\text{D}\text{L}_l}\mathbf{a}(u_{x,\text{D}\text{L}_l},u_{y,\text{D}\text{L}_l})
+
\sum_{k=1}^{K}
\bar{\psi}_{\text{U}\text{L}_k}\mathbf{a}(u_{x,\text{U}\text{L}_k},u_{y,\text{U}\text{L}_k}) \\
&\quad+
\bar{\psi}_{\text{S}}\mathbf{a}(u_{x,\text{S}},u_{y,\text{S}}).
\end{aligned}
\end{equation}
To satisfy the unit-modulus constraint of the RIS elements, a phase-only projection is applied to each element:
$
\phi_m
=
e^{j\angle[\tilde{\boldsymbol{\phi}}]_m}.
$
It should be noted that the phase-only projection is adopted to obtain unit-modulus RIS coefficients from the weighted combination of the selected steering vectors. This parameterization avoids directly optimizing the phase of each RIS element, thereby reducing the dimensionality of the DRL action space and the associated learning complexity, particularly as the RIS size increases. The resulting phase configuration provides a structured and computationally efficient means of exploring feasible RIS configurations through DRL.
\subsubsection{Reward Function}
The reward function is designed to prioritize the satisfaction of the sensing and communication QoS requirements while providing an additional incentive for improving the achievable communication rates beyond their minimum required levels. The sensing SINR is mapped to the target detection probability, while the communication rates are computed according to the corresponding signal models of the relay-assisted or RIS-assisted architecture.

The false alarm probability is fixed at $P_{\mathrm{fa}}=10^{-6}$ throughout this paper. Following the detection model in~\cite{b6, b23}, the target detection probability is expressed in terms of the first-order Marcum-$Q$ function as
$
P_\text{d}
=
Q_1
\left(
\sqrt{2\mathrm{SINR}_{\text{T}}},
\sqrt{-2\ln(P_{\mathrm{fa}})}
\right),
\label{eq:pd_marcum}
$
where $Q_1(\cdot,\cdot)$ denotes the first-order Marcum-$Q$ function. Since direct evaluation of the Marcum-$Q$ function during iterative DRL training is computationally expensive, a piecewise linear approximation is used to evaluate the target detection probability:
\begin{equation}
P_\text{d}=
\begin{cases}
0, & \mathrm{SINR}_{\text{T}}^{\mathrm{dB}}<5,\\[1mm]
\dfrac{\mathrm{SINR}_{\text{T}}^{\mathrm{dB}}-5}{10},
& 5\le \mathrm{SINR}_{\text{T}}^{\mathrm{dB}}<15,\\[2mm]
1, & \mathrm{SINR}_{\text{T}}^{\mathrm{dB}}\ge15,
\end{cases}
\label{eq:pd}
\end{equation}
where
$
\mathrm{SINR}_{\text{T}}^{\mathrm{dB}}
=
10\log_{10}\!\left(\mathrm{SINR}_{\text{T}}\right).
$

To jointly account for sensing and communication performance, the
proposed reward function consists of two complementary components.
Since sensing and communication metrics have different numerical
scales, directly combining them may cause one objective to dominate
the learning process. Therefore, the relevant performance metrics are
normalized to the range $[0,1]$ to provide a balanced contribution from
the different objectives and improve the stability of DRL training.

Accordingly, the normalized sensing and communication metrics are
defined as
\begin{align}
\bar{P}_\text{d}
&=
\min\!\left(
\frac{P_\text{d}}{P_\text{d}^{\text{T}}},
1
\right),\\
\bar{R}_{\text{U}_k}
&=
\min\!\left(
\frac{R_{\text{U}_k}}
{\tau^{\text{UL}}},
1
\right),
\quad
k=1,\ldots,K,\\
\bar{R}_{\text{D}_l}
&=
\min\!\left(
\frac{R_{\text{D}_l}}
{\tau^{\text{DL}}},
1
\right),
\quad
l=1,\ldots,L,
\end{align}
where $P_\text{d}^{\text{T}}$ denotes the target detection probability associated
with the sensing SINR threshold $\gamma^{\text{T}}$ for the fixed false alarm
probability $P_{\mathrm{fa}}$.

The first reward component is designed to guide the DRL agent toward
satisfying the sensing and communication QoS requirements and is
expressed as
\begin{equation}
r_1
=
\frac{1}{3}\bar{P}_\text{d}
+
\frac{1}{3K}
\sum_{k=1}^{K}
\bar{R}_{\text{U}_k}
+
\frac{1}{3L}
\sum_{l=1}^{L}
\bar{R}_{\text{D}_l}.
\label{eq:r1}
\end{equation}
By normalizing the performance metrics and limiting them to one, the
contribution of each objective remains bounded. Once a sensing or
communication QoS requirement is satisfied, the corresponding
normalized metric reaches one, preventing the first reward component
from continuously favoring additional resource allocation to an
already satisfied requirement.

To further distinguish among feasible resource-allocation solutions
that satisfy the required QoS levels, a second reward component is
introduced to provide an additional incentive for improving the
communication rates. It is defined as
\begin{equation}
r_2
=
\frac{1}{2K}
\sum_{k=1}^{K}
\frac{R_{\text{U}_k}}
{R_{\text{U}_k}+R_{\text{UL}}^{\max}}
+
\frac{1}{2L}
\sum_{l=1}^{L}
\frac{R_{\text{D}_l}}
{R_{\text{D}_l}+R_{\text{DL}}^{\max}},
\label{eq:r2}
\end{equation}
where
$
R_{\text{UL}}^{\max}
=
\beta\tau^{\text{UL}},
\qquad
R_{\text{DL}}^{\max}
=
\beta\tau^{\text{DL}},
\label{eq:rmax}
$
and $\beta=4$ is used throughout this paper. The parameter $\beta$
determines the operating range over which $r_2$ remains sensitive to
rate improvements. Smaller values of $\beta$ cause earlier saturation
of $r_2$, reducing its ability to distinguish among high-rate feasible
solutions, whereas larger values make the reward less sensitive to
rate improvements within the considered operating range. In the
simulations, $\beta=4$ is selected to provide a suitable tradeoff
between learning stability and reward discrimination.

Finally, the overall reward is defined as
\begin{equation}
r
=
(1-\omega)r_1
+
\omega r_2,
\label{eq:reward}
\end{equation}
where $\omega=0.25$. This weighting factor gives priority to satisfying the sensing and communication QoS requirements while retaining an additional incentive for improving the communication rates beyond their minimum required levels.
\begin{algorithm}[!t]
\caption{Twin Delayed Deep Deterministic Policy Gradient (TD3) for Solving Problems~\eqref{eq:opp1} and~\eqref{eq:opp2}}
\label{alg:TD3}
\begin{algorithmic}[1]

\State \textbf{Input:}
Actor $\mu(\mathbf{s}|\theta^\mu)$; critics
$Q_j(\mathbf{s},\mathbf{a}|\theta^{Q_j})$, $j\in\{1,2\}$;
target networks $\mu'$, $Q_1'$, $Q_2'$; replay buffer $\mathcal{D}$;
$\gamma$, $\tau_u$, $B$, $d$, $\sigma_e$, $\sigma_s$, $c$,
$N_{\mathrm{ep}}$, $T$, $\eta_a$, and $\eta_c$.

\State Initialize networks randomly and set
$\theta^{\mu'}\leftarrow\theta^\mu$,
$\theta^{Q_j'}\leftarrow\theta^{Q_j}$, $j\in\{1,2\}$.

\For{each episode $=1$ to $N_{\mathrm{ep}}$}
    \State Initialize a channel realization and obtain $\mathbf{s}$.

    \For{each training step $=1$ to $T$}
        \State Select
        $\mathbf{a}=\Pi_{\mathcal{A}}
        \left(\mu(\mathbf{s}|\theta^\mu)+\boldsymbol{\epsilon}_e\right)$,
        where
        $\boldsymbol{\epsilon}_e\sim\mathcal{N}
        (\mathbf{0},\sigma_e^2\mathbf{I})$.

        \State Execute $\mathbf{a}$, evaluate the system performance,
        and obtain $(r,\mathbf{s}')$; store
        $(\mathbf{s},\mathbf{a},r,\mathbf{s}')$ in $\mathcal{D}$.

        \If{$|\mathcal{D}|\geq B$}
            \State Sample $B$ transitions
            $(\mathbf{s}_i,\mathbf{a}_i,r_i,\mathbf{s}'_i)$ from $\mathcal{D}$.

            \State Set
            $\boldsymbol{\epsilon}_i=
            \operatorname{clip}
            (\mathcal{N}(\mathbf{0},\sigma_s^2\mathbf{I}),-c,c)$ and
            $\mathbf{a}'_i=
            \Pi_{\mathcal{A}}
            (\mu'(\mathbf{s}'_i)+\boldsymbol{\epsilon}_i)$.

            \State Compute
            $y_i=r_i+\gamma\min_{j\in\{1,2\}}
            Q_j'(\mathbf{s}'_i,\mathbf{a}'_i)$ and update
            \[
            L_{Q_j}=
            \frac{1}{B}\sum_{i=1}^{B}
            \left[
            y_i-Q_j(\mathbf{s}_i,\mathbf{a}_i|\theta^{Q_j})
            \right]^2,
            \quad j\in\{1,2\}.
            \]

            \State Update $\theta^{Q_1}$ and $\theta^{Q_2}$ by gradient
            descent with learning rate $\eta_c$.

            \If{the training step is a multiple of $d$}
                \State Update the actor by maximizing
                \[
                J(\theta^\mu)=
                \frac{1}{B}\sum_{i=1}^{B}
                Q_1\left(
                \mathbf{s}_i,
                \mu(\mathbf{s}_i|\theta^\mu)
                \middle|\theta^{Q_1}
                \right),
                \]
                using gradient ascent with learning rate $\eta_a$.

                \State Soft-update target networks:
                \[
                \theta^{Q_j'}\leftarrow
                \tau_u\theta^{Q_j}+(1-\tau_u)\theta^{Q_j'},
                \quad
                \theta^{\mu'}\leftarrow
                \tau_u\theta^\mu+(1-\tau_u)\theta^{\mu'}.
                \]
            \EndIf
        \EndIf

        \State $\mathbf{s}\leftarrow\mathbf{s}'$.
    \EndFor
\EndFor

\State \textbf{Output:}
Optimized policy $\mu(\mathbf{s}|\theta^\mu)$ and corresponding
resource allocation variables.

\end{algorithmic}
\end{algorithm}
\subsection{TD3- and PPO-Based Algorithms}
Based on the defined MDP formulation, both TD3 and PPO learn resource allocation policies by interacting with the corresponding ISAC environment. 

TD3 employs a deterministic actor and two critic networks. The critics estimate the expected return of each state-action pair, while the actor learns to select actions that maximize this estimate. The critic target is calculated as
\begin{equation}
y_i=r_i+\gamma\min_{j\in\{1,2\}}
Q_j'(\mathbf{s}_i',\mathbf{a}_i'),
\end{equation}
where $r_i$ is the immediate reward, $\gamma$ is the discount factor, and $Q_j'$ denotes the target critic. The minimum of the two target critics is used to reduce Q-value overestimation.

In contrast, PPO employs a stochastic actor and a value-function critic. The actor learns a policy by maximizing the following clipped objective:
\begin{equation}
L^{\mathrm{clip}}(\theta)=
\frac{1}{B}\sum_{i=1}^{B}
\min\left[
\rho_i(\theta)\hat{A}_i,
\operatorname{clip}(\rho_i(\theta),1-\epsilon,1+\epsilon)
\hat{A}_i
\right],
\end{equation}
where $\rho_i(\theta)=
\frac{\pi_\theta(\mathbf{a}_i|\mathbf{s}_i)}
{\pi_{\theta_{\mathrm{old}}}(\mathbf{a}_i|\mathbf{s}_i)}$
is the probability ratio between the current and old policies,
$\hat{A}_i$ is the advantage estimate obtained using GAE,
and $\epsilon$ controls the policy update range. The clipping
operator is defined as $\operatorname{clip}(x,a,b)=\min(\max(x,a),b)$,
which limits $x$ to the interval $[a,b]$. The critic estimates the
state value to support advantage calculation. The detailed training
procedures of the two algorithms are presented in Algorithms~\ref{alg:TD3} and~\ref{alg:PPO}, respectively.
\begin{algorithm}[!t]
\caption{Proximal Policy Optimization (PPO) for Solving Problems~\eqref{eq:opp1} and~\eqref{eq:opp2}}
\label{alg:PPO}
\begin{algorithmic}[1]

\State \textbf{Input:}
Actor $\pi_\theta(\mathbf{a}|\mathbf{s})$; critic $V_\phi(\mathbf{s})$;
$\gamma$, $\lambda$, $\epsilon$, $B$, $N_{\mathrm{ep}}$, $T$, $E$,
$\eta_a$, and $\eta_c$.

\For{each training episode $=1$ to $N_{\mathrm{ep}}$}
    \State Initialize a channel realization and obtain $\mathbf{s}$.
    \State Set $\theta_{\mathrm{old}}\leftarrow\theta$.

    \For{each training step $=1$ to $T$}
        \State Sample $\mathbf{a}\sim\pi_{\theta_{\mathrm{old}}}(\mathbf{a}|\mathbf{s})$.

        \State Execute $\mathbf{a}$, evaluate the system performance,
        and obtain $(r,\mathbf{s}')$; store
        $(\mathbf{s},\mathbf{a},r,\mathbf{s}',
        \log\pi_{\theta_{\mathrm{old}}}(\mathbf{a}|\mathbf{s}))$.

        \State $\mathbf{s}\leftarrow\mathbf{s}'$.
    \EndFor

    \State Compute
    \[
    \delta_i=r_i+\gamma V_\phi(\mathbf{s}_{i+1})-V_\phi(\mathbf{s}_i),
    \qquad
    \hat{A}_i=\sum_{l=0}^{T-i}
    (\gamma\lambda)^l\delta_{i+l},
    \]
    and
    \[
    G_i=\hat{A}_i+V_\phi(\mathbf{s}_i).
    \]

    \For{epoch $=1$ to $E$}
        \State Sample mini-batches of size $B$ from the rollout.

        \State Compute
        \[
        \rho_i(\theta)=
        \frac{\pi_\theta(\mathbf{a}_i|\mathbf{s}_i)}
        {\pi_{\theta_{\mathrm{old}}}(\mathbf{a}_i|\mathbf{s}_i)}.
        \]

        \State Update the actor by maximizing
        \[
        L^{\mathrm{clip}}
        =
        \frac{1}{B}\sum_{i=1}^{B}
        \min\left[
        \rho_i(\theta)\hat{A}_i,
        \operatorname{clip}
        \left(\rho_i(\theta),1-\epsilon,1+\epsilon\right)
        \hat{A}_i
        \right],
        \]
        using gradient ascent with learning rate $\eta_a$.

        \State Update the critic by minimizing
        \[
        L_V=
        \frac{1}{B}\sum_{i=1}^{B}
        \left[G_i-V_\phi(\mathbf{s}_i)\right]^2,
        \]
        using gradient descent with learning rate $\eta_c$.
    \EndFor

\EndFor

\State \textbf{Output:}
Optimized policy $\pi_\theta(\mathbf{a}|\mathbf{s})$ and corresponding
resource allocation variables.

\end{algorithmic}
\end{algorithm}
\section{Simulation Results}
\begin{table}[!t]
\caption{Simulation Parameters}
\label{tab:simulation_parameters}
\centering
\renewcommand{\arraystretch}{1.2}
\begin{tabular}{lc}
\hline
\textbf{Parameter} & \textbf{Value} \\
\hline
\multicolumn{2}{c}{\textit{System Parameters}}\\
\hline
Number of BS and relay transmit antennas, $N_t$ & $8$ \\
Number of BS and relay receive antennas, $N_r$ & $8$ \\
Clutter angles, $\theta_{\text{I}}$ & $[-20^\circ,\,20^\circ]$ \\
BS-Relay, $\theta_{\text{r}}$ & $15^\circ$ \\
Number of RIS elements, $M$ & $2048$ \\
RIS dimensions, $(M_1,M_2)$ & $(64,32)$ \\
Noise power, $P_n$ & $-89$ dBm \\
Maximum BS transmit power, $P_{\text{B}}^{\max}$ & $43$ dBm \\
Maximum relay transmit power, $P_{\text{R}}^{\max}$ & $30$ dBm \\
Maximum uplink user transmit power, $P_{\text{UL}}$ & $23$ dBm \\
Downlink communication rate threshold, $\tau^{\text{DL}}$ & $2$ bps/Hz \\
Uplink communication rate threshold, $\tau^{\text{UL}}$ & $1$ bps/Hz \\
Sensing SINR threshold, $\gamma^{\text{T}}$ & $10$ dB \\
Carrier frequency & $28$ GHz \\
Residual SI gain ($\alpha_{\mathrm{SI}}$) & $-110$ dB \\
\hline
\multicolumn{2}{c}{\textit{Common DRL Parameters}}\\
\hline
Actor learning rate, $\eta_a$ & $1\times10^{-4}$ \\
Critic learning rate, $\eta_c$ & $1\times10^{-3}$ \\
Discount factor, $\gamma$ & $0.1$ \\
Mini-batch size, $B$ & $128$ \\
Training episodes, $N_{\mathrm{ep}}$ & $10000$ \\
Steps per episode, $T$ & $10$ \\
Hidden neurons in the first fully connected layer, $F_{\mathrm{C1}}$ & 512 \\
Hidden neurons in the second fully connected layer, $F_{\mathrm{C2}}$ & 512 \\
\hline
\multicolumn{2}{c}{\textit{TD3-Specific Parameters}}\\
\hline
Target-network update coefficient, $\tau_u$ & $0.95$ \\
Delayed policy update interval, $d$ & 2 \\
Exploration-noise decay factor
& $0.991$ \\
Minimum exploration-noise standard deviation, $\sigma_{e,\min}$
& $10^{-4}$ \\
Target-policy smoothing noise, $\sigma_s$ & 0.2 \\
Target-policy noise clipping parameter, $c$ & 0.5 \\
\hline
\multicolumn{2}{c}{\textit{PPO-Specific Parameters}}\\
\hline
GAE parameter, $\lambda$ & $0.95$ \\
PPO optimization epochs, $E$ & $6$ \\
PPO clipping parameter, $\epsilon$ & $0.2$ \\
\hline
\end{tabular}
\end{table}
\subsection{Parameter Setup}
The main simulation parameters used in this paper are summarized in Table~\ref{tab:simulation_parameters}, while additional simulation settings are specified in the following.
We set $d_0=1$\,m, $C_0=61.38$\,dB, and the path-loss exponent to $n=2$ and $n=4$ for the LoS and NLoS channel models, respectively.

The BS is located $5$\,m away from the relay or RIS, while each clutter scatterer is positioned $3$\,m from the BS and relay or RIS. In each channel realization, the communication users are randomly distributed around the relay or RIS according to a truncated Gaussian distribution, i.e., $d_{U_k}\sim\mathcal{N}(\mu_U=5,\sigma_U^2=4)$, with distances constrained to the range of $[1,9]$\,m. The sensing target distances from the BS, relay, and RIS are independently generated according to a uniform distribution over $[1,9]$\,m. For a fair comparison between communication and sensing performance, the round-trip sensing path loss is assumed to be equal to the path loss corresponding to the target distance, rather than the product of the path losses of the forward and return links.
The geometric angles from the relay or RIS to the communication users and from the relay, RIS, and BS to the sensing target are independently generated according to a uniform distribution, i.e., $\theta \sim \mathcal{U}[-10^\circ,\,10^\circ]$, to capture small random angular deviations around the nominal alignment.

The target RCS follows the Swerling III model.
$
\alpha_{\rm T}
\sim
\Gamma
\left(
2,\,
\frac{\bar{\sigma}}{2}
\right),
$
where $\bar{\alpha}$ denotes the average target RCS, corresponding to an average value of $0$\,dBsm. The clutter RCS is assumed to be deterministic with a value of $40$\,dBsm.
\subsection{Simulation Results}
Before presenting the simulation results, the computational complexity of the proposed DRL algorithms is analyzed. As summarized in Table~\ref{tab:simulation_parameters}, the neural networks employ two fully connected hidden layers. For this architecture, the computational cost of one forward or backward propagation is proportional to
$
F_{\mathrm{in}}F_{\mathrm{C1}}+
F_{\mathrm{C1}}F_{\mathrm{C2}}+
F_{\mathrm{C2}}F_{\mathrm{out}},
$
where $F_{\mathrm{in}}$ and $F_{\mathrm{out}}$ denote the input and output dimensions of the network, respectively. Accordingly, the computational costs of updating the actor and critic networks, denoted by $C_{\mathrm{actor}}$ and $C_{\mathrm{critic}}$, depend on their respective network dimensions.

In TD3, two critic networks are updated at every training step, whereas the actor is updated once every $d$ steps. Thus, its training complexity is proportional to
\[
\mathcal{O}\left(N_{\mathrm{ep}}T
\left[2C_{\mathrm{critic}}+
\frac{1}{d}C_{\mathrm{actor}}\right]\right).
\]

In PPO, each collected trajectory is reused for $E$ optimization epochs, resulting in a training complexity proportional to
\[
\mathcal{O}\left(N_{\mathrm{ep}}TE
[C_{\mathrm{actor}}+C_{\mathrm{critic}}]\right).
\]

These expressions indicate that PPO's computational cost increases linearly with $E$, as both the actor and critic networks are optimized over multiple epochs. In contrast, TD3 reduces the frequency of actor updates by a factor of $d$, while updating both critic networks at every training step. Consequently, the relative training complexity of the two algorithms depends on their network architectures and update frequencies.
\begin{figure}[!h]
\centering
\includegraphics[width=\columnwidth]{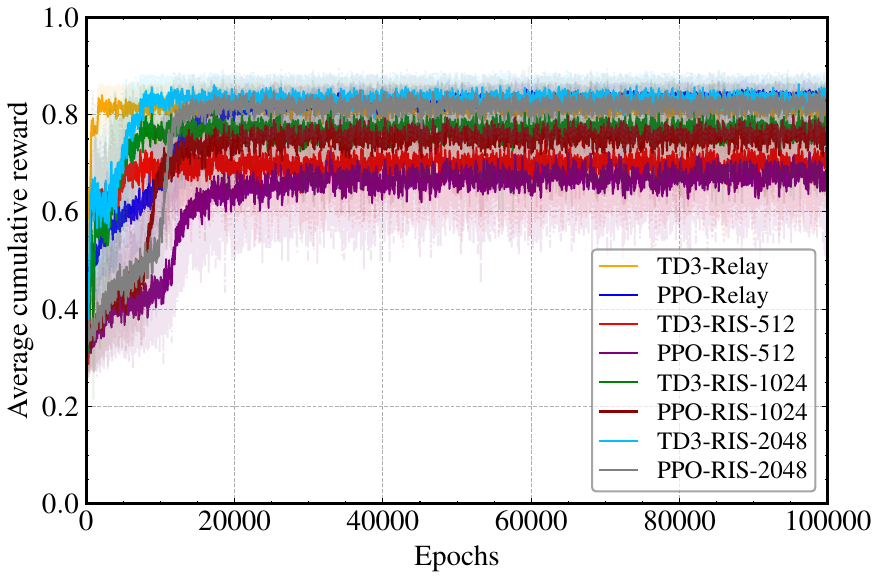}
\caption{Average cumulative reward of RIS-assisted and relay-assisted architectures for different RIS sizes (512, 1024, and 2048 elements).}
\label{fig:LoS}
\end{figure}
\begin{figure*}[!t]
\centering
\includegraphics[width=\textwidth]{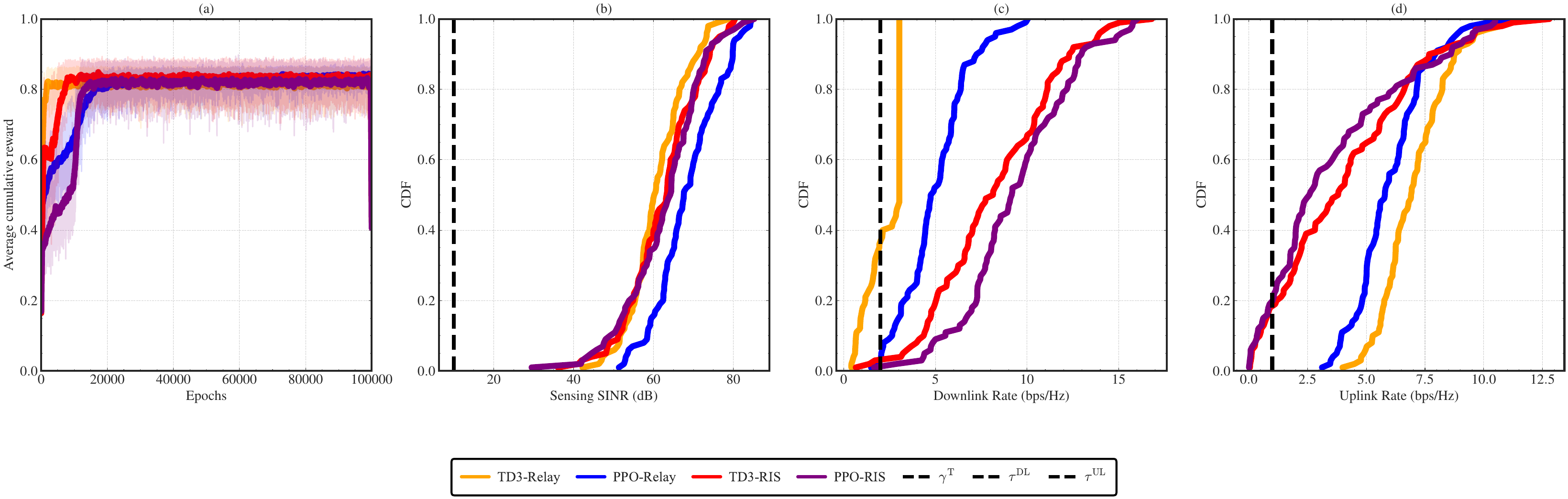}
\caption{
Performance comparison of the proposed DRL algorithms for the considered relay-assisted and RIS-assisted ISAC systems under the one-user communication and LoS sensing scenario. (a) Convergence behavior in terms of the average cumulative reward. (b) CDF of the sensing SINR. (c) CDF of the achievable downlink rate. (d) CDF of the achievable uplink rate.
}
\label{fig:LOS_1user}
\end{figure*}
\begin{figure*}[!t]
\centering
\includegraphics[width=\textwidth]{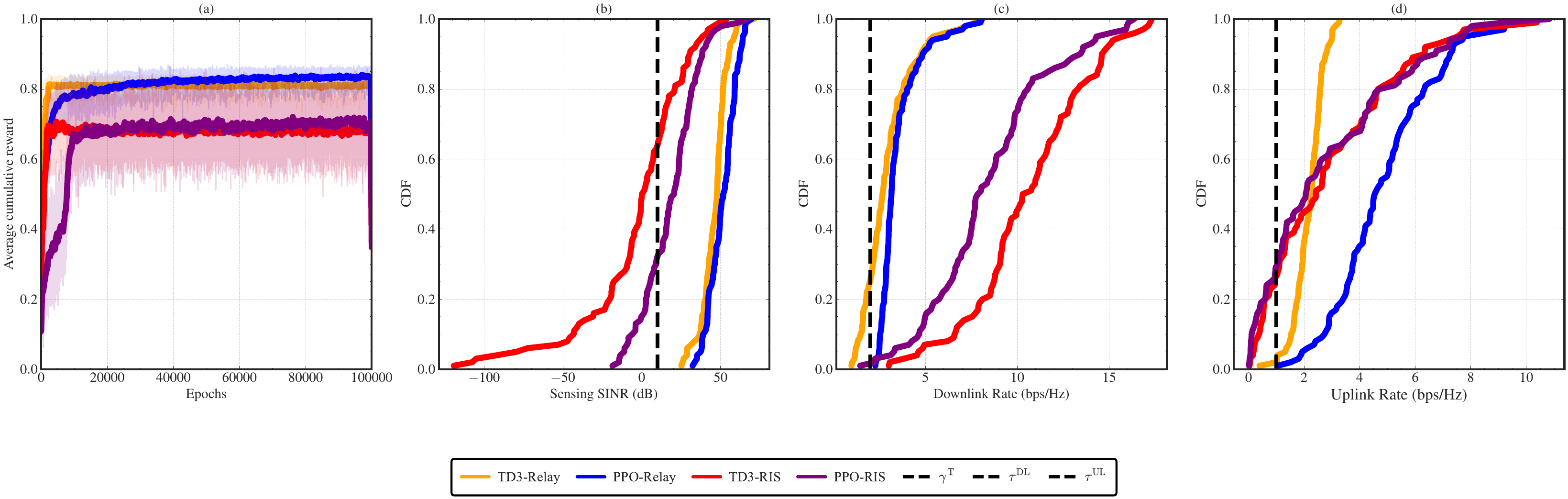}
\caption{
Performance comparison of the proposed DRL algorithms for the considered relay-assisted and RIS-assisted ISAC systems under the one-user communication and NLoS sensing scenario. (a) Convergence behavior in terms of the average cumulative reward. (b) CDF of the sensing SINR. (c) CDF of the achievable downlink rate. (d) CDF of the achievable uplink rate.
}
\label{fig:NLOS_1user}
\end{figure*}

Following the complexity analysis, the convergence behavior of the proposed DRL algorithms and the impact of RIS size are investigated. Fig.~\ref{fig:LoS} compares TD3- and PPO-based resource allocation for the relay-assisted and RIS-assisted ISAC architectures under NLoS communication and LoS sensing, considering one downlink user, one uplink user, and one sensing target. Both algorithms exhibit stable convergence and achieve nearly similar final rewards.

For the RIS-assisted architecture, increasing the number of reflecting elements from 512 to 2048 improves the achieved reward by providing higher passive beamforming gain. This trend is consistent with~\cite{b13}, which shows that a larger RIS can mitigate the performance degradation caused by cascaded propagation loss. Under the considered configuration, the RIS-assisted architecture with 2048 reflecting elements achieves performance similar to the relay-assisted architecture; therefore, this RIS size is adopted in the subsequent comparisons between the two architectures.
\begin{figure*}[!t]
\centering
\includegraphics[width=\textwidth]{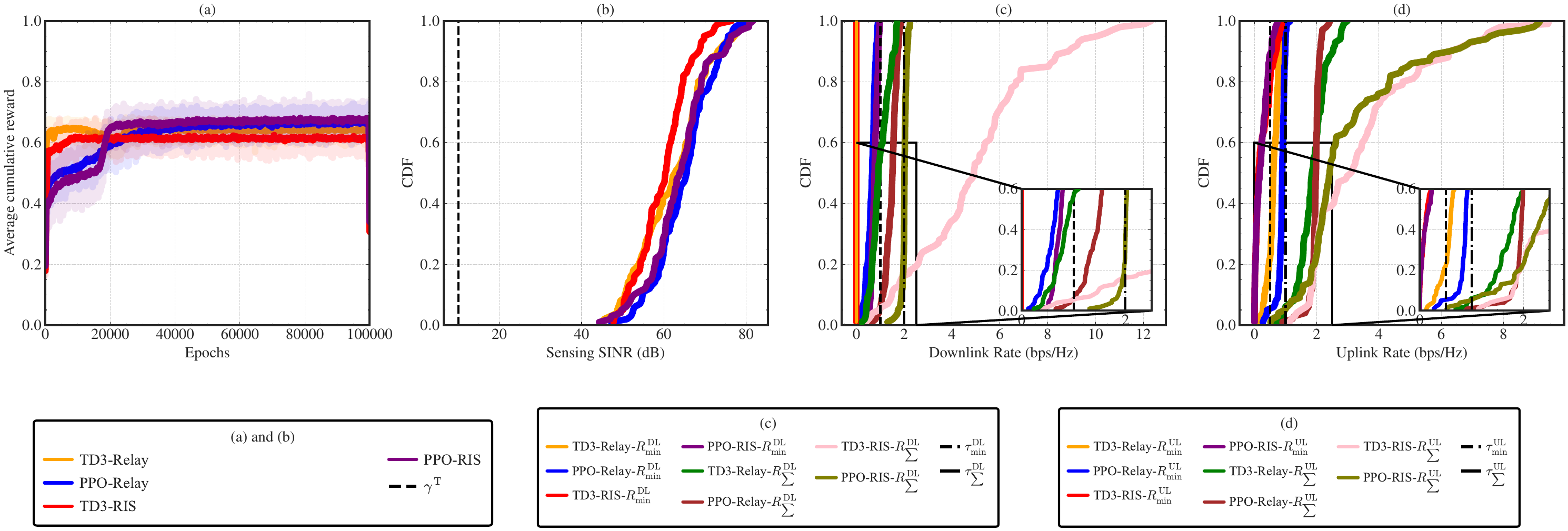}
\caption{
Performance comparison of the proposed DRL algorithms for the considered relay-assisted and RIS-assisted ISAC systems under the two-user communication and LoS sensing scenario. (a) Convergence behavior in terms of the average cumulative reward. (b) CDF of the sensing SINR. (c) CDF of the achievable downlink rate. (d) CDF of the achievable uplink rate.
}
\label{fig:LOS_2users}
\end{figure*}
\begin{figure*}[!t]
\centering
\includegraphics[width=\textwidth]{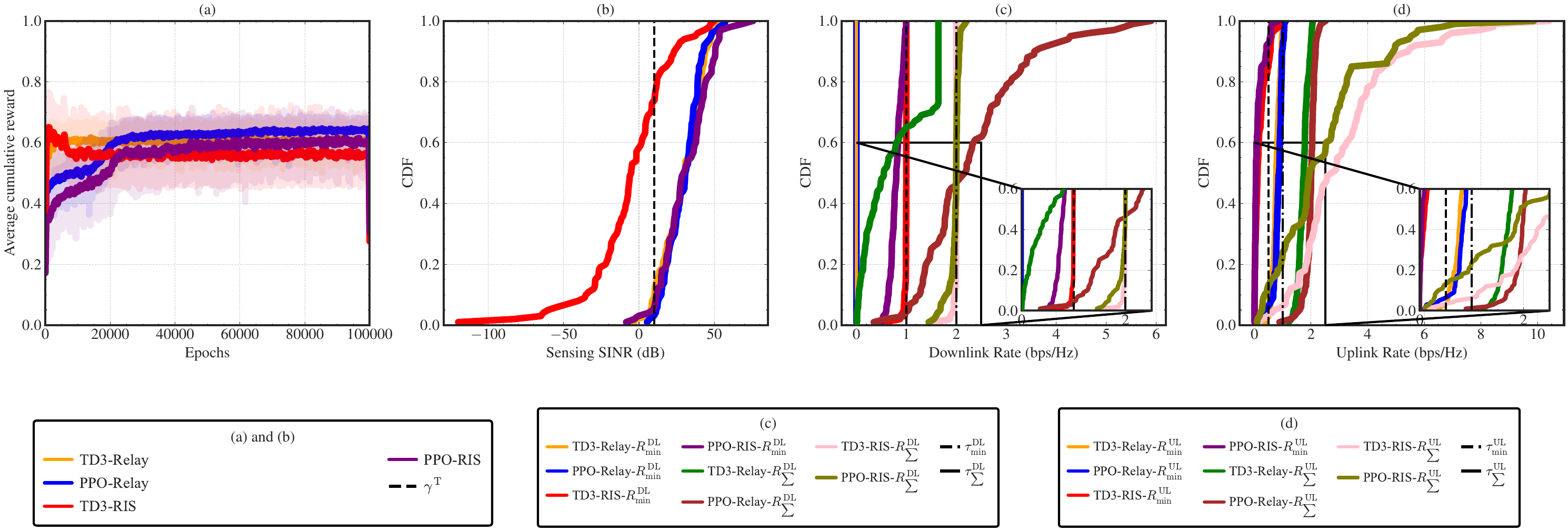}
\caption{
Performance comparison of the proposed DRL algorithms for the considered relay-assisted and RIS-assisted ISAC systems under the two-user communication and NLoS sensing scenario. (a) Convergence behavior in terms of the average cumulative reward. (b) CDF of the sensing SINR. (c) CDF of the achievable downlink rate. (d) CDF of the achievable uplink rate.
}
\label{fig:NLOS_2users}
\end{figure*}

To evaluate the proposed relay-assisted and RIS-assisted ISAC architectures, the convergence behavior of the DRL algorithms is examined using the average cumulative reward, while the resulting system performance is assessed in terms of sensing SINR, downlink achievable rate, and uplink achievable rate. For each setting, the DRL agent is trained for $10,000$ episodes, with $10$ interaction steps per episode, yielding $100,000$ training steps. During training, the agent interacts with the environment under randomly generated channel conditions to learn the resource allocation policy. After training, the learned policy is fixed, with no further parameter updates during evaluation. Its performance is then evaluated over $100$ independently generated channel realizations. For each realization, all three performance metrics are recorded and averaged over the evaluation realizations.

Fig.~\ref{fig:LOS_1user} illustrates the performance of the TD3- and PPO-based resource allocation schemes for relay-assisted and RIS-assisted ISAC architectures under LoS sensing and NLoS communication conditions, with one uplink user, one downlink user, and one sensing target. Both algorithms achieve stable convergence, with all schemes satisfying the sensing SINR requirement of 10 dB. RIS-assisted ISAC achieves higher downlink rates due to the additional beamforming gain provided by the RIS. The median downlink rates of RIS-assisted ISAC are approximately 63\% and 47\% higher than those of relay-assisted ISAC for TD3 and PPO, respectively. Conversely, the median uplink rates of RIS-assisted ISAC are approximately 53\% and 67\% lower than those of relay-assisted ISAC for TD3 and PPO, respectively. Within the relay-assisted architecture, TD3 achieves a higher uplink rate, whereas PPO provides a higher downlink rate.

Turning to the NLoS sensing scenario, Fig.~\ref{fig:NLOS_1user} compares the TD3- and PPO-based resource allocation schemes for relay-assisted and RIS-assisted ISAC architectures. Both algorithms exhibit stable convergence, with comparable final rewards within each architecture. The relay-assisted architecture achieves substantially higher sensing SINR, with nearly all samples satisfying the 10-dB sensing requirement, whereas only approximately 40\% and 65\% of the samples satisfy this requirement for TD3- and PPO-based RIS-assisted ISAC, respectively. The RIS-assisted architecture provides higher downlink rates, with median rates approximately 70\% and 55\% higher than those of relay-assisted ISAC for TD3 and PPO, respectively. For uplink transmission, relay-assisted ISAC generally achieves higher rates, although the performance difference is less pronounced with TD3.

For the two-user communication scenarios, the downlink and uplink performance is characterized by the lowest individual-user data rates and the corresponding sum rates, denoted by \(R_{\min}^{\mathrm{DL}}\), \(R_{\sum}^{\mathrm{DL}}\), \(R_{\min}^{\mathrm{UL}}\), and \(R_{\sum}^{\mathrm{UL}}\), respectively. The corresponding QoS thresholds are denoted by \(\tau_{\min}^{\mathrm{DL}}\), \(\tau_{\sum}^{\mathrm{DL}}\), \(\tau_{\min}^{\mathrm{UL}}\), and \(\tau_{\sum}^{\mathrm{UL}}\), respectively.

With two uplink and two downlink users under LoS sensing, Fig.~\ref{fig:LOS_2users} highlights the differences between TD3 and PPO in satisfying individual-user QoS requirements. Both algorithms converge stably and generally satisfy the sensing requirement, with PPO achieving a slightly higher final reward. Although RIS assistance under TD3 yields a higher \(R_{\sum}^{\mathrm{DL}}\), it does not consistently satisfy the QoS threshold on \(R_{\min}^{\mathrm{DL}}\). In contrast, PPO provides a higher \(R_{\min}^{\mathrm{DL}}\) in the relay-assisted configuration and achieves a more balanced uplink and downlink performance in terms of the lowest individual-user data rates and the corresponding sum rates.

The two-user NLoS-sensing results in Fig.~\ref{fig:NLOS_2users} further illustrate the interaction between architecture selection, algorithm choice, and QoS satisfaction. The relay-assisted architecture achieves higher training rewards, while PPO provides slightly higher converged rewards than TD3 for both architectures. Both relay-assisted schemes and the PPO-based RIS-assisted scheme satisfy the sensing QoS requirement, whereas the TD3-based RIS-assisted scheme fails to meet the required sensing threshold. Regarding communication performance, RIS assistance provides a higher \(R_{\sum}^{\mathrm{DL}}\) and a higher \(R_{\min}^{\mathrm{DL}}\), whereas neither relay-assisted scheme consistently satisfies the QoS threshold on \(R_{\min}^{\mathrm{DL}}\). In contrast, the RIS-assisted schemes exhibit limitations in satisfying the QoS threshold on \(R_{\min}^{\mathrm{UL}}\). PPO generally provides more favorable individual-user rate distributions, particularly in terms of the lowest individual-user data rates in the downlink and uplink.
\section{Conclusion}
In this paper, the performance of TW-FD-DF relay-assisted and RIS-assisted ISAC systems was compared under consistent system-level settings and two propagation scenarios: LoS sensing with NLoS communication and NLoS sensing with NLoS communication. For each architecture, a resource-allocation problem was formulated to maximize the aggregate uplink and downlink rates subject to communication and sensing QoS requirements and transmit power constraints. Both formulations account for RSI, communication-sensing interference, and clutter, while the relay-assisted architecture additionally considers uplink-downlink interference and the RIS-assisted architecture incorporates unit-modulus constraints on the reflection coefficients. The resulting nonconvex problems were modeled as Markov decision processes and addressed using TD3 and PPO. The numerical results show that increasing the RIS size from 512 to 2048 elements improves its performance, with the 2048-element RIS achieving performance comparable to that of the relay under the considered system settings. Across single-user and two-user configurations, each with one sensing target, the relay generally achieves higher uplink rates, particularly in the two-user case, whereas the RIS provides higher downlink rates. Both architectures exhibit comparable sensing SINR, although the relay-assisted architecture performs better under NLoS sensing conditions. Although TD3 and PPO achieve comparable convergence behavior and rewards, PPO generally yields more balanced resource allocation and more consistent satisfaction of communication and sensing QoS requirements. 
\bibliographystyle{IEEEtran}
\bibliography{IEEEabrv,references}

\end{document}